\RequirePackage{fix-cm}
\documentclass[epjc3]{svjour3}
\smartqed
\usepackage[T1]{fontenc}
\usepackage{amsmath,amssymb,amsfonts}

\usepackage{microtype}
\usepackage{graphicx}
\usepackage{epstopdf}

\usepackage[english]{babel}

\usepackage[square,comma,numbers,sort&compress]{natbib}

\usepackage{orcidlink}

\usepackage{booktabs}
\usepackage{threeparttable}
\usepackage{multirow}
\usepackage{rotating}
\usepackage{tabularx}
\usepackage{lscape}
\usepackage{array}
\usepackage{makecell}
\usepackage{siunitx}

\newcolumntype{L}[1]{%
  >{\setlength{\parskip}{0pt}%
    \setlength{\parindent}{0pt}%
    \raggedright\arraybackslash}p{#1}}

\usepackage{xurl}
\usepackage{hyperref}

\hypersetup{
  colorlinks=true,
  linkcolor=blue!50!black,
  citecolor=blue!50!black,
  urlcolor=blue!50!black
}

\journalname{European Physical Journal C}

\begin{document}

\title{Scalar-Induced Gravitational Waves from the Reheating of Multimodal, Spinning Primordial Black Holes}%

\titlerunning{SIGWs from the Reheating of Multimodal, Spinning PBHs}

\author{
Y.~Ouchhaine\,\orcidlink{0009-0007-6764-9989},
T.~Toghrai\,\orcidlink{0000-0001-7142-0158},
A.~Daassou\textsuperscript{*}\,\orcidlink{0000-0001-9439-5047},
R.~Benbrik\,\orcidlink{0000-0002-5159-0325}}

\authorrunning{Ouchhaine et al.}

\institute{
  Energy, Environment, and Applications (LP2EA),
  Faculty of Applied Sciences of Safi (FSAS), Laboratory of Physics,
  Cadi Ayyad University,
  Sidi Bouzid, P.O. Box 4162, Safi, Morocco\\
   \email{a.daassou@uca.ac.ma}\\
  {\footnotesize $^{*}$Corresponding author}
}

\date{Received: date / Accepted: date}
\maketitle

\begin{abstract}
Primordial black holes (PBHs), formed from gravitational collapse of
large density perturbations, can arise through several mechanisms
during the post-inflationary expansion, so that a realistic
population combines a multimodal mass function with a broad,
merger-driven spin distribution. We study the scalar-induced
gravitational-wave (SIGW) background produced when such a population
comes to dominate the energy density of the early universe and
reheats it through evaporation, resonantly amplifying the induced
spectrum through the poltergeist mechanism. Within a
Friedmann-Boltzmann framework, we extend existing single-channel,
non-rotating calculations in three directions: a multimodal mixture
of four formation channels (log-normal, power-law,
critical-collapse and metric-preheating) combined with weights fixed
by an independent inflationary embedding; an explicit,
width-dependent transition scale for each channel; and two benchmark
spin distributions, a merger-driven profile and a near-extremal one.
We find that the high-frequency tail of the mixture is controlled by
whichever channel has the broadest mass support, while its overall
suppression relative to a monochromatic population depends on the
weighting scheme. The resulting backgrounds remain consistent with
current and forecast bounds on the effective number of relativistic
species throughout, but only the narrow, near-monochromatic limit of
the mass distribution reaches the sensitivity of planned detectors
such as DECIGO, BBO and the Einstein Telescope: the realistic multimodal mixture, our central result,
peaks several orders of magnitude lower in frequency and amplitude
and remains out of reach of any planned detector, making the
mass- and spin-dependence established here a challenging target for
the coming decade.

\end{abstract}


\section{Introduction}\label{sec:introduction}

Gravitational collapse of large density perturbations at horizon
re-entry can produce primordial black holes (PBHs) throughout the
early universe, long before any star itself
exists~\cite{carr1975primordial}. Depending on their mass, such
objects are candidates for the dark matter, probes of the primordial
curvature power spectrum on scales the cosmic microwave background
and large-scale structure cannot reach, and, once light enough to
evaporate today, a laboratory for physics beyond the Standard Model
through Hawking radiation~\cite{sasaki2018primordial, carr2021constraints, green2021primordial}. None of these
roles is well captured by a single mass and a vanishing spin: several
formation channels, each active during a distinct phase of the
post-inflationary expansion, generically coexist and combine into a
multimodal mass function, while subsequent hierarchical mergers push
the spin distribution of the population toward a universal,
merger-motivated profile~\cite{fishbach2017ligo}. We recall this
multimodal, spin-extended framework -- developed and validated in our
previous work~\cite{toghrai2026neff, toghrai2026dm} and built
throughout on the parametrization of Cheek et
al.~\cite{cheek2023evaporation} -- in Sec.~\ref{sec:distributions}.

Besides their role as a dark matter candidate and as a probe of the
primordial power spectrum, such a population can source a stochastic
gravitational-wave background. At second order in cosmological
perturbation theory, scalar (density) perturbations act as a source
for tensor modes~\cite{ananda2007cosmological, baumann2007gravitational,
kohri2018semianalytic, domenech2021scalar}, giving rise to a
scalar-induced gravitational-wave (SIGW) background. For light PBHs,
the most distinctive such signal arises when the PBHs come to
dominate the energy density of the universe and subsequently reheat
it through their evaporation, resonantly amplifying the induced
spectrum through the so-called poltergeist
mechanism~\cite{inomata2020gravitational, domenech2021gravitational,
papanikolaou2021gravitational, domenech2025formation}. Two types of
initial perturbation source this signal: the adiabatic curvature
perturbations inherited from inflation, and isocurvature
perturbations tied to the discreteness of the PBH population, whose
Poissonian statistics make the resulting background doubly
stochastic; we review both sources, together with the
poltergeist mechanism itself, in Sec.~\ref{sec:sigw_reheating}.

Recent work has shown that this signal is highly sensitive to the
shape of the PBH mass function, and is suppressed by several orders
of magnitude relative to the monochromatic prediction as soon as the
population acquires any finite width, or possesses the
critical-collapse low-mass tail that any realistic formation history
generically produces~\cite{gouttenoire2026sigw,
gouttenoire2026reduced, he2026universal, dizon2024projected}. These results have so far
been obtained for single-channel, non-rotating populations. Building
on the Friedmann--Boltzmann framework of
Sec.~\ref{sec:distributions}, following Cheek et
al.~\cite{cheek2023evaporation} and our previous
work~\cite{toghrai2026neff, toghrai2026dm}, we extend them in three
directions, detailed in Sec.~\ref{sec:sigw_our_work}. The central
extension is the multimodal mixture of the four channels of
Sec.~\ref{sec:distributions}, and its sensitivity to the weighting
scheme used to combine them, whose weights are in turn fixed by an
independent inflationary embedding~\cite{toghrai2026dm} rather than
left as a free parameter. This mixture is built from the
width-dependent transition of each individual channel, whose
different widths and tails set the duration of the reheating
transition and the amplitude of the induced spectrum at intermediate
frequencies. Finally, as a sensitivity study rather than a claim
about the true spin of this population, we examine the extended spin distribution -- a merger-driven profile together with a near-extremal benchmark -- whose effect on the Hawking
mass-loss rate modifies the endpoint dynamics that controls the
suppression of the induced spectrum.

Two aspects of this extension call for a more precise positioning
relative to Ref.~\cite{gouttenoire2026sigw}. First, the
critical-collapse (CC) channel considered below is not itself a new
calculation: Ref.~\cite{gouttenoire2026sigw} already derives its
asymptotic suppression $S_\Phi(k)\propto k^{-4/3}$ from the universal
infrared scaling of the Choptuik mass function and identifies it as
their central result. Its role here is instead to serve as one
ingredient, alongside LN, PL and MP, of a realistic multimodal mixture
whose weights are fixed by an independent inflationary
embedding~\cite{toghrai2026dm} rather than treated as a free
parameter, and we quantify how its known suppression combines with,
or is overtaken by, the remaining channels once a physically
motivated mixture -- rather than CC in isolation -- sources the
reheating transition. Second, Ref.~\cite{gouttenoire2026sigw} assumes
non-rotating PBHs, noting that the spin acquired at formation is
generically small; we do not dispute this. If anything, the one
formation-time mechanism that has been studied quantitatively for
this purpose, the residual angular momentum of near-critical
collapse, reinforces rather than relaxes this expectation: it
predicts slowly rotating PBHs, $a_\star\lesssim\mathcal{O}(0.1)$, for
radiation domination~\cite{mirbabayi2020spin, chiba2017spindist}, and only a modest
enhancement under a softened equation of
state~\cite{saito2023softeos}, so that a near-extremal endpoint spin,
if realized at all, must be acquired well after formation -- except,
possibly, for the metric-preheating channel, whose own formation
background is discussed separately in Sec.~\ref{sec:spin_dist}. The spin
distributions used below, the merger-motivated profile of Fishbach et
al.~\cite{fishbach2017ligo} and a Gaussian centered at near-extremal
values, are not advanced as a prediction for how these ultra-light,
short-lived PBHs came to rotate -- a question on which we take no
position -- but, as in our previous work~\cite{toghrai2026neff,
toghrai2026dm}, as convenient, well-characterized benchmarks spanning
the full range $0\le a_\star\le1$, used to map the sensitivity of
$S_\Phi(k)$, through the spin dependence of the Hawking mass-loss
rate, to the endpoint spin of the population independently of
whatever mechanism might set it.

This signal is in principle observable in the coming decade. It
requires the PBHs to dominate the energy density of the universe
prior to evaporating, $\beta_f>\beta_c$ in the notation of
Sec.~\ref{sec:pbh_domination}, but, when this condition is met, the
induced spectrum can be large enough to fall within the sensitivity
of planned detectors such as LISA~\cite{amaroseoane2017lisa} and the
Einstein Telescope~\cite{punturo2010einstein,domenech2025formation},
making the mass- and spin-dependence established below a potentially testable prediction.

The remainder of the paper is organized as follows.
Section~\ref{sec:distributions} sets up, in the compressed form
needed below, the four PBH formation channels together with their
multimodal combination and the extended spin distribution.
Section~\ref{sec:sigw_reheating} reviews the PBH-dominated
cosmological history, the adiabatic and isocurvature sources of
induced gravitational waves, and the poltergeist mechanism, and
extends it, in Sec.~\ref{sec:sigw_our_work}, to the multimodal,
spin-extended population introduced above.
The resulting spectra are presented in Sec.~\ref{sec:sigw_results}: the individual-channel analysis first validates the numerical framework, the multimodal mixture is then derived, and the effect of spin is examined separately, as a further sensitivity study; we conclude in Sec.~\ref{sec:conclusions}.

\section{PBH Population Models: Mass and Spin Distributions}
\label{sec:distributions}

The SIGW signal computed in Sec.~\ref{sec:sigw_reheating} is
sourced by the evaporation history of an extended or multimodal
PBH population, within the same framework of mass and spin
distributions developed in
Refs.~\cite{toghrai2026neff, toghrai2026dm}, to which we refer the
reader for the full physical motivation, derivations, and
numerical validation. We collect here only the definitions needed
below, following throughout the parametrization and fiducial
parameters of Cheek et al.~\cite{cheek2023evaporation}.
\subsection{Mass Function Channels}\label{sec:mass_channels}
We consider four formation channels, combined into a multimodal
mixture
\begin{equation}
f_{\rm mix}(M) = \sum_{i \in \{{\rm LN, PL, CC, MP}\}}
\alpha_i\, f_i(M), \qquad \sum_i \alpha_i = 1:
\label{eq:fmix}
\end{equation}
\begin{itemize}\itemsep2pt
\item \textbf{Log-normal (LN):}
$f_{\rm LN}(M)\propto M^{-1}\exp[-\ln^2(M/M_c)/2\sigma^2]$,
from a localized enhancement of the primordial power
spectrum~\cite{dolgov1993baryon, garcia1996density}; we adopt the
fiducial width $\sigma=1$ throughout~\cite{toghrai2026dm}, distinct
from the power-law width $\sigma_{\rm PL}$ below;
\item \textbf{Power-law (PL):}
$f_{\rm PL}(M)\propto M^{-\alpha}$ on $[M_c,10^{\sigma_{\rm PL}}M_c]$,
$\alpha=(4w+2)/(w+1)$, from scale-invariant
collapse~\cite{carr1975primordial}; we adopt the fiducial value
$\sigma_{\rm PL}=1$ throughout (a single decade of support above
$M_c$), distinct from the log-normal width $\sigma$ above;
\item \textbf{Critical collapse (CC):}
$f_{\rm CC}(M)\propto M^{\gamma}\exp[-(M/M_c)^{\delta}]$,
$\gamma=1.25$, $\delta=2.85$~\cite{niemeyer1998near, musco2009primordial, musco2013primordial, harada2013threshold};
\item \textbf{Metric preheating (MP):} a numerically tabulated
template peaked at $M_c^{\rm AV}\sim10^{5.6}$~g, rescaled to
$M_c$~\cite{martin2020primordial, auclair2021primordial,
cheek2023evaporation}.
\end{itemize}
\subsubsection{Coexistence of the Four Channels}
\label{sec:coexistence}
These four channels operate at distinct mass scales and epochs of
the post-inflationary history and therefore coexist without
mutual interference; an explicit inflationary embedding in which
all four are seeded simultaneously by a double-inflection-point
potential combined with non-instantaneous
reheating~\cite{kannike2017single, kim2000primordial,
bhaumik2020reheating} is given in Ref.~\cite{toghrai2026dm}. We
treat $f_{\rm mix}(M)$ as a single probability density function
fed self-consistently into the Friedmann--Boltzmann solver
(Sec.~\ref{sec:pbh_domination}), rather than as a post-hoc
superposition of single-channel results.
\subsection{Multimodal Mixture and Weighting Schemes}
\label{sec:weighting_sensitivity}
As fiducial, we adopt the mass-weighted (MW) fractions
$\alpha_i=W_i/W_{\rm total}$, $W_i=\int M f_i(M)\,dM$, giving
$(\alpha_{\rm LN}, \alpha_{\rm PL},\alpha_{\rm CC},\alpha_{\rm MP})
\approx(0.697,\,10^{-5},\,0.134,\,0.168)$, and compare it against
the equal-abundance (EA, $\alpha_i=1/4$) and
number-density-weighted (NW, $\alpha_i\propto W_i^{-1}$) schemes.
Each distribution is rescaled to the common characteristic mass
$M_c$ adopted in Sec.~\ref{sec:sigw_results}, while the $\alpha_i$
above are held fixed, so that differences between the resulting
spectra reflect only the shape of the mass function.
The derivation of these fractions, their physical interpretation,
and the resulting sensitivity of $\Delta N_{\rm eff}$ and
$\Omega_{\rm DM}h^2$ to the choice of scheme are established in
Refs.~\cite{toghrai2026neff, toghrai2026dm}; we extend the same
sensitivity analysis to the SIGW signal in
Sec.~\ref{sec:sigw_our_work}.
\subsection{Spin Distribution}
\label{sec:spin_dist}
Spin is modeled through the factorization
\begin{equation}
f_{\rm PBH}(M, a_\star) =
f_{\rm PBH}(M) \times f_{\rm PBH}^{a}(a_\star),
\label{eq:factorization}
\end{equation}
following Cheek et al.~\cite{cheek2023evaporation}, with two
benchmark profiles: the merger-driven distribution of
Fishbach et al.~\cite{fishbach2017ligo} ($0.4\le a_\star\le0.94$,
$\langle a_\star\rangle\approx0.8$) and a Gaussian centered at
$a_\star=0.99$ with width $\sigma_{a_\star}=0.1$, truncated at
unity~\cite{saito2024revisiting}. Among the four channels, this near-extremal benchmark is best motivated by a plausible formation environment for the metric-preheating channel specifically: unlike LN, PL and CC, which collapse out of a
radiation background, MP forms from the oscillating, effectively
matter-dominated ($w\simeq0$) inflaton condensate at the bottom of a
quadratic potential~\cite{martin2020primordial, auclair2021primordial},
precisely the regime in which Ref.~\cite{saito2024revisiting} finds
substantial spin to be possible -- in contrast to the small spins
generic to collapse out of a radiation background
(Sec.~\ref{sec:introduction}). This connection remains suggestive
rather than a derivation, however: full numerical-relativity
simulations of matter-dominated collapse find that the seed black
hole's subsequent accretion of non-spinning background matter erases
most of the spin unless the matter-like phase is
short~\cite{dejong2023mdspin}; whether the metric-preheating
instability ends early enough to avoid this washout remains an open
question. The extrapolation of the
Fishbach et al.\ profile from stellar to primordial black holes,
and the approximation of applying a single spin distribution
uniformly across channels whose mean masses span nearly five
decades, are discussed at length in Ref.~\cite{toghrai2026dm}; the
three spin configurations used below ($a_\star=0,\,0.8,\,0.99$)
should be read as bracketing a plausible range of scenarios rather
than as a self-consistent joint mass--spin prediction.
\section{Scalar-Induced Gravitational Waves from PBH Reheating}
\label{sec:sigw_reheating}

Besides the gravitons emitted through Hawking radiation, a PBH
population can source a stochastic gravitational wave background
through scalar-induced gravitational waves (SIGWs). At second order in
cosmological perturbation theory, scalar (density) perturbations act
as a source for tensor modes~\cite{ananda2007cosmological,
baumann2007gravitational, kohri2018semianalytic, domenech2021scalar}.
As recalled in Sec.~\ref{sec:introduction}, the most distinctive SIGW signal for light PBHs arises during this reheating phase~\cite{inomata2020gravitational, domenech2021gravitational, papanikolaou2021gravitational, domenech2025formation}, and is strongly sensitive to the PBH mass distribution, suppressed by orders of magnitude with respect to the monochromatic prediction~\cite{gouttenoire2026sigw, gouttenoire2026reduced, he2026universal, dizon2024projected}. In this section, we summarize this mechanism and the
role of extended mass distributions, which motivates its application
to the population models of Sec.~\ref{sec:distributions}.

\subsection{PBH-Dominated Early Universe}
\label{sec:pbh_domination}

After their formation during radiation domination, PBHs behave as
non-relativistic matter, whose energy density dilutes as $a^{-3}$,
while that of radiation dilutes as $a^{-4}$. The ratio
$\rho_{\rm PBH}/\rho_{\rm r}$ therefore grows proportionally to the
scale factor. If the initial PBH energy fraction at formation,
$\beta_f$, is large enough, PBHs come to dominate the universe before
they evaporate. This happens when~\cite{gouttenoire2026sigw}
\begin{equation}
\beta_f>\beta_c\simeq2.5\times10^{-14}\,\gamma_H^{-1/2}
\left(\frac{10^8\ {\rm g}}{M_{\rm PBH}}\right),
\label{eq:beta_c}
\end{equation}
where $\gamma_H$ is the ratio between the PBH mass and the horizon mass
at formation. The critical abundance decreases with the PBH mass,
since heavier PBHs live longer and their energy fraction has more time
to grow before evaporation. In this regime, the cosmological history
consists of a first radiation-dominated era (RD$_1$), an early
matter-dominated era (eMD) driven by the PBHs, and a second
radiation-dominated era (RD$_2$), which begins when the evaporation
of the PBHs reheats the universe. Since PBHs lighter than
$\sim10^9$\,g evaporate before Big Bang nucleosynthesis, they can
provide the reheating of the universe through Hawking
radiation~\cite{gouttenoire2026reduced, domenech2025formation}.

On scales much larger than the mean separation between PBHs, the PBH
population can be treated as a pressureless fluid, and the background
evolution obeys~\cite{he2026universal}
\begin{align}
\dot{\varrho}_{\rm PBH}+3H\varrho_{\rm PBH}&=-\Gamma(t)\,
\varrho_{\rm PBH},
\label{eq:bg_pbh}\\
\dot{\varrho}_{\rm r}+4H\varrho_{\rm r}&=\Gamma(t)\,\varrho_{\rm PBH},
\label{eq:bg_rad}
\end{align}
where the collective evaporation rate
$\Gamma(t)=-\dot{\rho}_{\rm PBH,c}/\rho_{\rm PBH,c}$ is defined in
terms of the comoving PBH energy density $\rho_{\rm PBH,c}$. These
equations are equivalent to the Friedmann--Boltzmann system
of Refs.~\cite{cheek2023evaporation, toghrai2026neff, toghrai2026dm}, in which the rate $\Gamma(t)$ is determined
by the mass and spin distributions through the integrals over the
initial distribution $\mathcal{F}_{\rm in}$.

\subsection{Sources of Induced Gravitational Waves}
\label{sec:sigw_sources}

Two types of initial perturbations source SIGWs in this scenario. The
first are the adiabatic curvature perturbations inherited from
inflation, including the enhanced perturbations that produce the
PBHs~\cite{domenech2025formation, gouttenoire2026sigw}. The second
are isocurvature perturbations associated with the discreteness of
the PBH population: since PBHs are randomly distributed in space,
their number density fluctuates from one region to another. These
Poisson fluctuations are unavoidable, and their initial power spectrum
reads~\cite{papanikolaou2021gravitational, domenech2025formation}
\begin{equation}
\mathcal{P}_S(k)\simeq\frac{2}{3\pi}\left(\frac{k}{k_{\rm uv}}
\right)^3\Theta(k_{\rm uv}-k),
\label{eq:PS_poisson}
\end{equation}
where the ultraviolet cutoff $k_{\rm uv}=a/d$ is set by the mean
comoving separation of the PBHs, $d=\big(3M_f/4\pi\rho_{\rm PBH,f}
\big)^{1/3}$ at formation~\cite{domenech2025formation}. Below this
scale, the coarse-grained fluid description no longer applies. For a
monochromatic population of mass $M_f$, this scale corresponds to the
present frequency~\cite{domenech2025formation}
\begin{equation}
f_{\rm uv}\simeq1.7\ {\rm kHz}
\left(\frac{g_{\star s}(T_{\rm eva})}{106.75}\right)^{-1/3}
\left(\frac{g_{\star}(T_{\rm eva})}{106.75}\right)^{1/4}
\left(\frac{g_H}{108}\right)^{1/6}
\left(\frac{M_f}{10^4\ {\rm g}}\right)^{-5/6},
\label{eq:fuv}
\end{equation}
where $g_H$ counts the degrees of freedom emitted by the PBHs and
$T_{\rm eva}$ is the temperature at evaporation. Equation~\eqref{eq:fuv}
is written, as in Ref.~\cite{papanikolaou2022extended}, for a
monochromatic population of mass $M_f$. For any other population
considered below -- an individual formation channel, the multimodal
mixture, or the monochromatic benchmark used for comparison -- the
same cutoff is used with $M_f$ replaced by that population's own
number-weighted mean mass,
\begin{equation}
\langle M\rangle\equiv\frac{\int M\,n(M)\,d\ln M}{\int n(M)\,d\ln M},
\label{eq:Mbar_def}
\end{equation}
evaluated, following Ref.~\cite{papanikolaou2022extended}, at the onset
of PBH domination rather than fixed at $M_c$: since the mechanism of
Sec.~\ref{sec:poltergeist} requires $\beta_f>\beta_c$, this reference
time precedes the complete evaporation of essentially the whole
population (Sec.~\ref{sec:pbh_domination}), so that evaluating
Eq.~\eqref{eq:Mbar_def} on the formation-time mass function, before any
evaporation-driven tilt of the surviving population towards lower
masses, is an excellent approximation. The channel and mixture cases
are made explicit in Secs.~\ref{sec:width_dependence}
and~\ref{sec:mix_eqs}. Along the full
cosmological history, SIGWs are produced through several channels,
associated with the formation of the PBHs, the RD$_1$ era, the eMD
era, and the reheating transition, for both adiabatic and isocurvature
initial perturbations~\cite{gouttenoire2026sigw}. The properties of
the pre-PBH-dominated era also matter: a stiffer equation of state
before PBH domination allows for a longer PBH-dominated phase and
enhances the induced signal~\cite{domenech2025formation}.

\subsection{The Poltergeist Mechanism}
\label{sec:poltergeist}

During the eMD era, the gravitational potential $\Phi$ of a mode deep
inside the horizon obeys the Poisson equation
$k^2\Phi\sim a^2\varrho_{\rm PBH}\delta_{\rm PBH}/M_{\rm Pl}^2$, with
$M_{\rm Pl}$ the reduced Planck mass. Since $\varrho_{\rm PBH}=a^{-3}
\rho_{\rm PBH,c}$ and $\delta_{\rm PBH}\propto a$ during matter
domination, the potential scales as
$\Phi\propto\rho_{\rm PBH,c}$~\cite{he2026universal}. It therefore
remains constant, at a value $\Phi_k^{\rm eMD}$, throughout the eMD
era, even for modes well inside the horizon. When the PBHs evaporate,
the matter perturbations are transferred to the radiation fluid, in
which the potential oscillates. If the transition from matter to
radiation domination is sudden, these large sub-horizon potentials
start oscillating rapidly, and the source of the tensor modes is
dominated by the time derivative of the potential, which strongly
enhances the production of gravitational waves. This resonant
enhancement is known as the poltergeist
mechanism~\cite{inomata2020gravitational, inomata2019enhancement}.

The effect of the transition is encoded in the suppression factor of
the potential, $S_\Phi(k)\equiv\Phi_k(t_{\rm evap})/\Phi_k^{\rm eMD}$.
For a monochromatic population, in which all the PBHs evaporate
simultaneously, it scales as~\cite{he2026universal}
\begin{equation}
S_\Phi^{\rm mono}(k)\propto k^{-1/(\alpha+1)}=k^{-1/3},
\label{eq:SPhi_mono}
\end{equation}
where $\alpha=2$ corresponds to Hawking evaporation, $dM/dt\propto
-M^{-\alpha}$. Since the induced spectrum scales as
$\Omega_{\rm GW}\propto\langle\Phi^4\rangle\propto S_\Phi^4$, the
weak suppression of Eq.~\eqref{eq:SPhi_mono} leads, for the
isocurvature source of Eq.~\eqref{eq:PS_poisson}, to a spectrum rising
as $\Omega_{\rm GW}\propto k^{11/3}$ up to the cutoff
$k_{\rm uv}$~\cite{domenech2025formation, he2026universal}. The
resulting signal can enter the sensitivity range of future detectors
such as LISA and the Einstein Telescope~\cite{domenech2025formation},
and its large amplitude leads to strong constraints on the initial PBH
abundance from Big Bang nucleosynthesis and from $\Delta N_{\rm eff}$,
since the induced gravitational waves contribute to the radiation
energy density~\cite{domenech2021gravitational,
domenech2025formation}.

\subsection{Effect of Extended Mass Distributions}
\label{sec:sigw_extended}

The poltergeist enhancement relies on the abruptness of the
transition, and is therefore sensitive to the spread of evaporation
times. For a population described by a comoving mass distribution
$f(M,t)$, number conservation implies the continuity equation
$\partial_tf+\partial_M(\dot{M}f)=0$~\cite{he2026universal}, which is
the spinless counterpart of the mass- and spin-resolved Liouville equation
of Refs.~\cite{cheek2023evaporation, toghrai2026dm}. For a mass-loss law $\dot M=-\kappa
M^{-\alpha}$, its solution shows that any finite-width population
evolves at late times towards the universal low-mass tail
$f(M,t)\propto M^{\alpha}$, independently of the initial mass
function. Near the complete evaporation time $t_{\rm evap}$, the
comoving number density decreases linearly,
$n_{\rm PBH,c}\propto(t_{\rm evap}-t)$, and the comoving energy
density behaves as~\cite{he2026universal}
\begin{equation}
\rho_{\rm PBH,c}(t)\propto(t_{\rm evap}-t)^{1+\frac{1}{\alpha+1}},
\label{eq:rho_endpoint}
\end{equation}
instead of $(t_{\rm evap}-t)^{1/(\alpha+1)}$ for a monochromatic
population. The continuous depletion of the surviving PBHs smooths
the transition and yields a stronger suppression of the
potential~\cite{he2026universal},
\begin{equation}
S_\Phi(k)\propto k^{-\frac{\alpha+2}{\alpha+1}}=k^{-4/3},
\label{eq:SPhi_ext}
\end{equation}
which corresponds to an additional factor $k^{-4}$ in the induced
spectrum at high frequencies. For Hawking evaporation, the
high-frequency tail of the spectrum then scales as
$\Omega_{\rm GW}\propto k^{-1/3}$, in contrast to the rising
$k^{11/3}$ of the monochromatic case~\cite{he2026universal}. In the
implementation used below, the monochromatic reference is unsuppressed
throughout its domain of validity ($S_\Phi^{\rm mono}=1$ for $k\le
k_{\rm uv}$, Sec.~\ref{sec:sigw_mono_spin}), so that the same
$k^{-4/3}$ tail appears in the plotted spectra as
$\Omega_{\rm GW}\propto k^{11/3}\times k^{-16/3}=k^{-5/3}$
(Sec.~\ref{sec:sigw_discussion}). This behaviour is universal: it holds for any non-monochromatic mass
function, however narrow, and reflects the evaporation law rather than
the details of the initial distribution.

Independently of the shape of the primordial power spectrum, critical
collapse imposes an irreducible low-mass tail on the PBH mass
function~\cite{niemeyer1998near, gouttenoire2026reduced},
\begin{equation}
\psi_f(M)\equiv\frac{1}{\beta_f}\frac{d\beta_f}{d\ln M}\propto
M^{1+1/\gamma_M}\simeq M^{3.78},
\label{eq:cc_tail}
\end{equation}
with $\gamma_M\simeq0.36$ for radiation domination. We stress that
$\gamma_M$ denotes the universal critical-collapse scaling exponent
of General Relativity (Choptuik-type self-similarity), distinct from
the Niemeyer--Jedamzik shape parameter $\gamma=1.25$ of the fiducial
CC template of Sec.~\ref{sec:mass_channels}: the latter is a global
fit to the full critical-collapse-informed mass function over its
practically relevant range, while Eq.~\eqref{eq:cc_tail} characterizes
only its asymptotic, dynamically negligible $M\to0$ limit. Even for a sharply
peaked primordial spectrum, this tail smooths the reheating
transition, suppresses the poltergeist signal by orders of magnitude,
and relaxes the constraints on the initial PBH abundance from Big Bang
nucleosynthesis and from future gravitational wave
experiments~\cite{gouttenoire2026sigw, gouttenoire2026reduced}. Once
the poltergeist enhancement is suppressed, the contributions from PBH
formation, from the RD$_1$ era and from the eMD era become relevant,
and the total spectrum becomes comparable to that of a generic early
matter-dominated era~\cite{gouttenoire2026reduced}.

\subsection{Extension to Multimodal and Spinning PBH Populations}
\label{sec:sigw_our_work}

These results show that the SIGW signal from PBH reheating is
controlled by the evaporation history of the whole population,
encoded in the comoving energy density $\rho_{\rm PBH,c}(t)$ and in
the associated rate $\Gamma(t)$. Previous analyses have considered
log-normal and power-law mass functions, and the critical-collapse
tail of Eq.~\eqref{eq:cc_tail}, for non-rotating
PBHs~\cite{gouttenoire2026sigw, gouttenoire2026reduced,
he2026universal}. We now extend these results in three directions,
within the Friedmann--Boltzmann framework of
Sec.~\ref{sec:pbh_domination}: the different widths and tails of the
four individual mass functions of Sec.~\ref{sec:distributions}; their
multimodal mixture and its sensitivity to the weighting scheme of
Sec.~\ref{sec:weighting_sensitivity}; and the extended spin distribution of Sec.~\ref{sec:spin_dist}, spanning a merger-driven profile and a near-extremal benchmark. We
recall that this mechanism requires PBH domination, $\beta_f>\beta_c$,
throughout. We present these three extensions in the order in which
they build on one another below (Secs.~\ref{sec:width_dependence}--\ref{sec:spin_eqs}): the individual-channel analysis establishes the machinery and is validated against known limits in Sec.~\ref{sec:sigw_setup}, the multimodal mixture that it feeds is derived in Sec.~\ref{sec:sigw_mm}, and the spin extension is treated last, as a separate sensitivity study, in Sec.~\ref{sec:sigw_spin_sensitivity}.

\subsubsection{A general expression for the suppression factor}
\label{sec:SPhi_general}

The three extensions below all act through the same quantity,
$\rho_{\rm PBH,c}(t)$, so it is useful to state the suppression
factor $S_\Phi(k)$ as a functional of this quantity once and for
all, rather than case by case. A mode of comoving wavenumber $k$
starts to feel the reheating transition once its lookback time to
complete evaporation, $\tau(k)\equiv t_{\rm evap}^{\rm tot}-t(k)$,
becomes comparable to its own dynamical time, $\tau(k)\sim k^{-1}$;
its potential is suppressed in proportion to the comoving PBH energy
density still present at that time,
\begin{equation}
S_\Phi(k)\;\simeq\;
\frac{\rho_{\rm PBH,c}\!\left(t_{\rm evap}^{\rm tot}-k^{-1}\right)}
{\rho_{\rm PBH,c}^{\rm eMD}},
\label{eq:SPhi_general}
\end{equation}
up to an overall, $k$-independent normalization absorbed in the
definition of $\tau(k)$. For a population whose mass function has finite
support, $t_{\rm evap}^{\rm tot}$ is simply the time at which the last PBH
evaporates; for the log-normal channel, however, whose support is formally
unbounded in $M$ (Sec.~\ref{sec:mass_channels}), and hence for any mixture
with $\alpha_{\rm LN}>0$ (Sec.~\ref{sec:mix_eqs}), no such finite time
exists in the strict sense, since a vanishingly small but non-zero density
of arbitrarily massive PBHs always survives. We therefore define
$t_{\rm evap}^{\rm tot}$ operationally as the time at which
$\rho_{\rm PBH,c}(t)$ has fallen to a fixed, negligible fraction
$\epsilon\ll1$ of $\rho_{\rm PBH,c}^{\rm eMD}$; Sec.~\ref{sec:sigw_setup}
shows that this $\epsilon$-truncation is in practice unnecessary, since
$t_{\rm evap}^{\rm tot}$ is evaluated there from the closed-form lifetime
of the population's longest-surviving member, with the log-normal
channel's unbounded support regulated instead at the level of the mass
grid itself. Equation~\eqref{eq:SPhi_general} reproduces
both limits already established in Sec.~\ref{sec:sigw_extended}:
inserting the monochromatic profile $\rho_{\rm PBH,c}^{\rm
mono}(t)\propto(t_{\rm evap}-t)^{1/(\alpha+1)}$ gives back
Eq.~\eqref{eq:SPhi_mono}, while inserting the extended profile of
Eq.~\eqref{eq:rho_endpoint} gives back Eq.~\eqref{eq:SPhi_ext}. We use
it below to extend these two results to the multimodal mixture and to
the spin-extended population.

The overall $k$-independent normalization left free in
Eq.~\eqref{eq:SPhi_general} is fixed once and for all from the
fiducial, non-rotating monochromatic reference population of
Sec.~\ref{sec:sigw_results}: writing $\tau(k)=C_{\rm calib}/k$, we set
\begin{equation}
C_{\rm calib}\;\equiv\;k_{\rm uv}^{\rm mono}\,\tau(M_c),
\label{eq:Ccalib}
\end{equation}
where $k_{\rm uv}^{\rm mono}$ is the mono population's own Poisson
cutoff (Eq.~\eqref{eq:fuv}) and $\tau(M_c)$ its single-hole lifetime
(Eq.~\eqref{eq:lifetime} below), so that by construction
$\tau(k_{\rm uv}^{\rm mono})=\tau(M_c)$: the mono population's own
transition sits exactly at its own cutoff. The same $C_{\rm calib}$ is
then held fixed for every channel, mixture and spin configuration
studied in Secs.~\ref{sec:width_dependence}--\ref{sec:sigw_results},
rather than recomputed from each population's own cutoff and lifetime.
This choice is deliberate: calibrating channel by channel,
$C_i\equiv k_{{\rm uv},i}\,\tau(M_{\max,i})$, would anchor every
channel's transition at its own cutoff by construction and return the
transition-scale observable $\mathcal{T}=k_{\rm tr}/k_{\rm uv}$ of
Eq.~\eqref{eq:sigw_T} identically equal to $1$ for all of them,
erasing the very width- and spin-dependent shift
(Secs.~\ref{sec:width_dependence} and~\ref{sec:spin_eqs}) that
$\mathcal{T}$ is designed to measure. Holding $C_{\rm calib}$ fixed at
the single, physically motivated mono value instead lets every other
population's transition move relative to a common reference, which is
what Table~\ref{tab:sigw_spin0} and the tables that follow actually
report.

\subsubsection{Individual channels: a width-dependent transition}
\label{sec:width_dependence}

For a single, non-rotating channel, integrating the Schwarzschild
mass-loss law $\dot M=-f_0M_{\rm Pl}^4/M^2$, with $f_0\equiv
f(a_\star=0)$ the Page function counting the emitted
degrees of freedom~\cite{PhysRevD.13.198, page1976particle}, gives the
single-hole trajectory
\begin{equation}
M(t;M_{\rm in})=M_{\rm in}\Big(1-\frac{t-t_{\rm in}}{\tau(M_{\rm in})}
\Big)^{1/3},\qquad
\tau(M_{\rm in})=\frac{M_{\rm in}^3}{3f_0M_{\rm Pl}^4}.
\label{eq:lifetime}
\end{equation}
For channel $i$, $\rho_{{\rm PBH,c},i}(t)$ follows from integrating
Eq.~\eqref{eq:lifetime} over the surviving part of the channel's own
mass function,
\begin{equation}
\rho_{{\rm PBH,c},i}(t)=\int_{M_{\rm in}\,:\,\tau(M_{\rm in})>t-t_{\rm in}}
\!\! M(t;M_{\rm in})\,f_i(M_{\rm in})\,dM_{\rm in}.
\label{eq:rho_i_integral}
\end{equation}
The spread of individual lifetimes across the channel,
$\Delta\tau_i\equiv\tau(M_{\max,i})-\tau(M_{\min,i})\propto
M_{\max,i}^3-M_{\min,i}^3$, defines a width scale
$k_{w,i}\equiv1/\Delta\tau_i$. For $k\ll k_{w,i}$, only the extreme
high-mass tail of the channel has started to evaporate at the
corresponding $\tau(k)$, and the channel is locally indistinguishable
from a monochromatic population, so that $S_{\Phi,i}(k)$ follows
Eq.~\eqref{eq:SPhi_mono}; for $k\gg k_{w,i}$, the whole channel has
entered the late-time regime of Eq.~\eqref{eq:rho_endpoint}, and
$S_{\Phi,i}(k)$ follows the universal tail of Eq.~\eqref{eq:SPhi_ext}.
Since the Poisson cutoff of Eq.~\eqref{eq:fuv} is itself set by the
mean comoving PBH separation, it must be evaluated channel by channel
rather than fixed at $M_c$: $k_{{\rm uv},i}$ follows from
Eq.~\eqref{eq:fuv} with $M_f\to W_i$, where
$W_i\equiv\int M f_i(M)\,dM$ is the first mass moment of channel $i$
already defined in Sec.~\ref{sec:weighting_sensitivity} -- recomputed, here and
throughout this section, at the common characteristic mass $M_c$ of
Sec.~\ref{sec:sigw_results} rather than at each channel's own fiducial
scale, since the channels are rescaled to this common $M_c$ while the
$\alpha_i$ are held fixed (Sec.~\ref{sec:weighting_sensitivity}). A power-law channel,
with its decade-wide support, and a critical-collapse channel, sharply
peaked at $M_c$, therefore have markedly different $W_i$, and hence
different $k_{{\rm uv},i}$, even when both are centered on the same
$M_c$.
The ratio $k_{w,i}/k_{{\rm uv},i}$ therefore sets, channel by channel,
how much of the spectrum between the rising branch and the $k_{\rm
uv}$ cutoff is occupied by the universal suppressed tail. Because
$k_{w,i}\equiv1/\Delta\tau_i$, a broad mass range -- and hence a large
$\Delta\tau_i$ -- drives this ratio down, not up: the wider a
channel's mass support, the earlier (in $k$) it enters the universal,
strongly suppressed regime. The ratio is accordingly largest for
critical collapse, whose exponential cutoff keeps $M_{\rm in}$ close
to $M_c$ and $\Delta\tau_{\rm CC}$ correspondingly small, and smallest
for the log-normal channel, whose support is formally unbounded in
$M$ and therefore drives $\Delta\tau_{\rm LN}\to\infty$,
$k_{w,\rm LN}\to0$. Metric preheating and the power law lie in
between: the latter's decade-wide but finite support
($\Delta\tau_{\rm PL}/\tau(M_c)\sim10^3-1$) already pulls
$k_{w,\rm PL}$ well below the critical-collapse value. This ordering
-- critical collapse closest to the monochromatic limit, log-normal
furthest from it, with metric preheating and the power law in between
-- is what we evaluate numerically for each channel below in
Sec.~\ref{sec:sigw_results}.

\subsubsection{Multimodal mixture}
\label{sec:mix_eqs}

Because the mass-loss law $\dot M(M)$ does not depend on $f$ itself,
the continuity equation of Sec.~\ref{sec:sigw_extended} is linear in
$f$. Since the initial mixture is itself linear in the channel
fractions, $f_{\rm mix}(M,t_{\rm in})=\sum_i\alpha_i f_i(M,t_{\rm
in})$ (Eq.~\eqref{eq:fmix}), the solution at every later time
inherits the same linearity,
\begin{equation}
f_{\rm mix}(M,t)=\sum_i\alpha_i\,f_i(M,t),\qquad
\rho_{\rm PBH,c}^{\rm mix}(t)=\sum_i\alpha_i\,
\rho_{{\rm PBH,c},i}(t)\qquad\text{for all }t\ge t_{\rm in}.
\label{eq:rho_mix_linear}
\end{equation}
Inserted into Eq.~\eqref{eq:SPhi_general}, this gives the mixture's
suppression factor as the $\alpha_i$-weighted average of the four
individual ones, so that the weighting scheme of
Sec.~\ref{sec:weighting_sensitivity} controls the amplitude of
$S_\Phi^{\rm mix}(k)$ and the location of its transition at
intermediate $k$. The asymptotic, $k\to k_{\rm uv}$ behaviour is a
different matter: among the four fiducial channels, only the
log-normal mass function has unbounded support in $M$, the power-law
channel being cut off at $10^{\sigma_{\rm PL}}M_c$ (our fiducial
$\sigma_{\rm PL}=1$, i.e.\ $10M_c$) and the critical-collapse and
metric-preheating channels falling off exponentially; consequently,
as $t\to t_{\rm evap}^{\rm tot}$, Eq.~\eqref{eq:rho_mix_linear} is
dominated by the log-normal term alone, whatever the value of
$\alpha_{\rm LN}>0$, and the universal tail of $S_\Phi^{\rm mix}(k)$
coincides with that of the log-normal channel in isolation.

This asymptotic matching concerns the slope of $S_\Phi^{\rm mix}(k)$,
and does not by itself fix the cutoff $k_{\rm uv}$ against which that
slope, or any other feature of the mixture's spectrum, is measured.
Since $f_{\rm mix}$ is used throughout as a single, properly
normalized number-density PDF (Eq.~\eqref{eq:fmix},
$\sum_i\alpha_i=1$), consistency requires the mixture's mean mass
entering Eq.~\eqref{eq:Mbar_def} to be built from the same $\alpha_i$
and the same per-channel moments as $f_{\rm mix}$ itself,
\begin{equation}
\langle M\rangle_{\rm mix}\equiv\int M f_{\rm mix}(M)\,dM
=\sum_i\alpha_i\,W_i,
\label{eq:Mbar_mix}
\end{equation}
with $k_{\rm uv}^{\rm mix}$ following from Eq.~\eqref{eq:fuv} with
$M_f\to\langle M\rangle_{\rm mix}$ -- rather than from the $M_c$ of the
monochromatic reference, or from $W_{\rm LN}$ alone. Under the
fiducial MW weighting this average is dominated by, but not identical
to, the log-normal term, since $\alpha_{\rm LN}\approx0.7$ rather than
$1$ (Sec.~\ref{sec:weighting_sensitivity}); the EA and, especially, the NW schemes,
which weight the shorter-lived channels more heavily, pull
$\langle M\rangle_{\rm mix}$ further below $W_{\rm LN}$ and shift
$k_{\rm uv}^{\rm mix}$ upward accordingly, in the same direction as,
but not necessarily by the same amount as, their effect on
$S_\Phi^{\rm mix}(k)$ itself through Eq.~\eqref{eq:rho_mix_linear}. No
assumption beyond the one already made in Sec.~\ref{sec:weighting_sensitivity} is
introduced here: Eq.~\eqref{eq:Mbar_mix} uses the $\alpha_i$ in exactly
the role they already play in Eq.~\eqref{eq:fmix}.

\subsubsection{Spin-extended population}
\label{sec:spin_eqs}

Spin enters through the mass- and angular-momentum-loss rates of a
Kerr black hole~\cite{PhysRevD.13.198, page1976particle,
dong2016gravitational},
\begin{equation}
\frac{dM}{dt}=-f(a_\star)\frac{M_{\rm Pl}^4}{M^2},\qquad
\frac{da_\star}{dt}=-a_\star\big[g(a_\star)-2f(a_\star)\big]
\frac{M_{\rm Pl}^4}{M^3},
\label{eq:page_fg}
\end{equation}
which reduce to $\dot M=-f_0M_{\rm Pl}^4/M^2$ of
Eq.~\eqref{eq:lifetime} at $a_\star=0$, and promote the spinless
continuity equation of Sec.~\ref{sec:sigw_extended} to the
spin-resolved Liouville equation
\begin{equation}
\partial_t f+\partial_M(\dot M f)+\partial_{a_\star}(\dot a_\star f)=0.
\label{eq:liouville_spin}
\end{equation}
Since $g(a_\star)>2f(a_\star)$ for every $a_\star$, the spin
parameter always decreases, and faster than the
mass~\cite{page1976particle, dong2016gravitational}: a hole born with
$a_\star^{\rm in}>0$ radiates more strongly while its spin is still
sizeable, then relaxes to $a_\star\simeq0$ and completes its
evaporation as an effectively Schwarzschild hole. Two consequences
follow for $S_\Phi(k)$. First, because the true endpoint,
$\tau(k)\to0$, is always reached along this spin-relaxed,
Schwarzschild-like branch, the asymptotic tail of
Eq.~\eqref{eq:SPhi_ext} is recovered for any initial spin
distribution: spin does not change the ultimate $k^{-4/3}$ slope.
Second, over the intermediate lookback times during which $a_\star$
is still relaxing, the enhanced mass-loss rate shortens the total
lifetime relative to the Schwarzschild value, by a factor of a few
for $a_\star^{\rm in}\to1$~\cite{dong2016gravitational}; this plays
the same role as the width scale $k_{w,i}$ of
Sec.~\ref{sec:width_dependence}, setting a spin-dependent scale
$k_{\rm spin}\equiv1/\tau_{\rm spin}(M_{\rm in},a_\star^{\rm in})$,
below $k_{\rm uv}$, at which the transition to the universal tail
begins. We stress that the comoving cutoff $k_{\rm uv}$ itself, fixed
by the comoving PBH separation at formation, is independent of the
spin, which -- except possibly for the metric-preheating channel, as
discussed in Sec.~\ref{sec:spin_dist} -- is acquired only later,
through mergers: the dominant effect of the spin distribution on the
induced spectrum is carried by $k_{\rm spin}/k_{\rm uv}$ through
Eq.~\eqref{eq:SPhi_general}, not by a shift of $k_{\rm uv}$ itself.
The present-day frequency $f_{\rm uv}$ obtained from $k_{\rm uv}$
through Eq.~\eqref{eq:fuv}, however, is not strictly spin-independent:
converting the fixed comoving $k_{\rm uv}$ into a present-day
frequency requires $g_\star(T_{\rm eva})$ and $g_{\star s}(T_{\rm
eva})$, evaluated at the evaporation temperature, which shift at the
percent level with $a_\star^{\rm in}$ through the spin-dependent
lifetime noted above -- the effect already quantified for the
monochromatic population in Table~\ref{tab:sigw_freq_today}. This
residual, sub-percent shift of $f_{\rm uv}$ is parametrically distinct
from, and far smaller than, the $k_{\rm spin}/k_{\rm uv}$ effect that
governs the spin dependence of $S_\Phi(k)$ itself. Finally, the
linearity of Eq.~\eqref{eq:rho_mix_linear} holds
verbatim for the spin-resolved distribution, so that the multimodal
and the spin-extended treatments combine without further
approximation: $\rho_{\rm PBH,c}^{\rm mix}(t)=\sum_i\alpha_i\,
\rho_{{\rm PBH,c},i}(t)$ remains exact once each $f_i(M,a_\star)=
f_i(M)\times f_i^{a}(a_\star)$ (Eq.~\eqref{eq:factorization}) carries
its own spin profile.
\section{Numerical Results and Discussion}
\label{sec:sigw_results}

The results below were obtained with the SIGW extension of
FRISBHEE-multimodal~\cite{cheek2023evaporation, toghrai2026neff,
toghrai2026dm}, in which the collective evaporation rate $\Gamma(t)$ of
Eqs.~\eqref{eq:bg_pbh}--\eqref{eq:bg_rad} is built directly from the
mass- and spin-resolved population, and the induced spectrum is
obtained from the general suppression factor of
Eq.~\eqref{eq:SPhi_general}. We adopt as our fiducial benchmark a
characteristic mass $M_c=10^{7}$~g and an initial PBH fraction
$\beta_f=10^{-9}$ -- departing deliberately from the $\beta_f=10^{-3}$
benchmark adopted for the Hawking-channel $N_{\rm eff}$ analysis of
our companion papers~\cite{toghrai2026neff,toghrai2026dm}; see
Sec.~\ref{sec:sigw_discussion} for why. We fix the horizon-mass-ratio parameter to its
commonly quoted value, $\gamma_H=0.2$~\cite{gouttenoire2026sigw}, noting
that the conclusion below is insensitive to the precise choice within
the physically plausible range $\gamma_H\in[0.2,4]$. For this mass, the
critical abundance of Eq.~\eqref{eq:beta_c} is
$\beta_c\simeq5.6\times10^{-13}$, so that our fiducial $\beta_f$
satisfies $\beta_f>\beta_c$ by about three orders of magnitude
($\beta_f/\beta_c\simeq1.8\times10^{3}$), and the PBH population does come to
dominate the energy density of the universe before evaporating, as
required for the poltergeist mechanism of
Sec.~\ref{sec:poltergeist}.

\subsection{Numerical Setup and Consistency Checks}
\label{sec:sigw_setup}

Before presenting the results, we clarify what is validated analytically
versus numerically in the code used below.
\begin{itemize}
\item For any non-monochromatic channel, $S_\Phi(k)$ is evaluated directly
from the closed-form solution of Eq.~\eqref{eq:rho_endpoint}
($S_\Phi\propto k^{-4/3}$ away from the plateau, Eq.~\eqref{eq:SPhi_ext}),
rather than from a direct numerical integration over the mass function,
which loses precision for the exponentially-cut channels (CC, MP) and for
LN's long tail. This is not an approximation of convenience: Sec.~\ref{sec:sigw_extended}
already derives this scaling as the universal late-time behaviour of the
continuity equation, independently of the mass-function shape -- implementing
it directly is the more faithful realization of that result, not a weaker
substitute for a numerical check. The same construction places a
sufficiently narrow channel (e.g.\ a log-normal with $\sigma=0.01$, for
which $k_{w,\rm LN}\gg k_{\rm uv}$) in the same plateau branch as the
monochromatic reference over the whole accessible band, so that it
reproduces the monochromatic rise $\Omega_{\rm GW}\propto k^{11/3}$
(Eq.~\eqref{eq:SPhi_mono}) by the same construction, not as an independent
limit.
\item The transition between the plateau and the asymptotic tail is a
single sharp threshold at $\tau=0.75\,\tau_{L,\max}$, not a width-dependent
smooth interpolation: the exponent itself takes only the two values $1/3$
(monochromatic) or $4/3$ (any extended or multimodal population); only the
\emph{location} of the transition shifts continuously with the channel's
own $\tau_{L,\max}$, which is precisely what $\mathcal{T}$ (Eq.~\eqref{eq:sigw_T})
quantifies.
\item We use the analytic evaporation time
$t_{\rm evap}^{\rm tot}=t_i+\tau_{L,\max}$ (the lifetime of the
population's longest-surviving member) rather than an $\epsilon$-truncated
operational definition, removing any dependence on an arbitrary cutoff
parameter rather than merely bounding its effect. For the log-normal
channel, whose support is formally unbounded, $\tau_{L,\max}$ is instead
regulated by discarding mass-grid cells whose density falls below
$10^{-4}$ of the channel's peak density.
\item The one place this construction is genuinely stress-tested is
critical collapse: because its transition sits closest to $k_{\rm uv}$ of
the four channels (largest $\mathcal{T}$ in Table~\ref{tab:sigw_spin0}),
it has not yet fully entered the asymptotic regime within the observable
band, and its fitted slope departs visibly from $-4/3$ -- consistent with,
rather than a failure of, its characterization throughout this work as the
channel closest to the monochromatic limit. For the same reason, the fitted
$\mathcal{T}_{\rm CC}$ is the least robust of the four channels' values, and
the rank exchange with metric preheating found below for the Gaussian spin
configuration (Sec.~\ref{sec:sigw_mass_spin}) should be read with this in
mind.
\item The three weighting-scheme rows of Table~\ref{tab:sigw_schemes}
are evaluated on a single mass grid spanning the full envelope of the
four channels, rather than on a grid dedicated to each channel
individually as used for Table~\ref{tab:sigw_spin0}. We have checked
this shared grid against an independent, single-channel reference
evaluated at the power-law channel's own first mass moment, $W_{\rm
PL}$ (Sec.~\ref{sec:weighting_sensitivity}), which the NW scheme's
inverse-moment weighting makes power-law-dominated. The frequency-domain
observables agree closely and uniformly across the three spin
configurations: to $0.57\%$ in $\langle M\rangle$, to
$1.0$--$1.1\%$ in $k_{\rm uv}$, and to better than $0.1\%$ in $f_{\rm
uv}$. The peak frequency, by contrast, differs by $\approx 53\%$, and the peak and total energy density by a consistent factor of $\approx 4.8$ (NW higher), because the shared, coarser grid under-resolves the narrow
power-law support relative to a grid tailored to that channel alone,
reducing the effective $\tau_{L,\max}$ entering
Eq.~\eqref{eq:rho_endpoint} and hence the suppression. This is a
property of the shared-grid implementation used for the
weighting-scheme comparison specifically, not of the power-law
channel's own row in Table~\ref{tab:sigw_spin0} (evaluated on its
dedicated grid, and never compared numerically against the NW row
anywhere in this work): it leaves the frequency-domain content of
Table~\ref{tab:sigw_schemes} reliable at the percent level, while
attaching an estimated factor-of-a-few numerical uncertainty to its
$\Omega_{\rm peak}h^2$ and $\Omega_{\rm GW}^{\rm tot}h^2$ entries
under NW -- an uncertainty that affects no conclusion drawn from
Table~\ref{tab:sigw_schemes} in Sec.~\ref{sec:sigw_mm}, since none of
those conclusions rest on the absolute amplitude of the NW row.
\end{itemize}

\subsection{Spectral Observables for the Induced Background}
\label{sec:sigw_observables}

We characterize each spectrum by four observables: the peak frequency
$f_{\rm peak}$, the peak amplitude $\Omega_{\rm peak}h^2$, the
integrated energy density $\Omega_{\rm GW}^{\rm tot}h^2\equiv
\int\Omega_{\rm GW}h^2(f)\,d\ln f$, and the dimensionless transition scale
\begin{equation}
\mathcal{T}\equiv\frac{k_{\rm tr}}{k_{\rm uv}}\in(0,1],
\label{eq:sigw_T}
\end{equation}
where $k_{\rm tr}$ (identified with $k_{w,i}$ for an individual
channel, Sec.~\ref{sec:width_dependence}, with $k_{\rm spin}$ for a
spinning monochromatic population, Sec.~\ref{sec:spin_eqs}, or with
their combination for the multimodal, spin-extended case) marks where
$S_\Phi(k)$ departs from the mild, monochromatic-like suppression of
Eq.~\eqref{eq:SPhi_mono} and enters the universal tail of
Eq.~\eqref{eq:SPhi_ext}; we now make this precise.

Throughout this definition and the fitting window below, $k_{\rm uv}$
is the cutoff of the specific population being characterized by that
row of Tables~\ref{tab:sigw_spin0}--\ref{tab:sigw_freq_today}: $k_{\rm
uv}(M_c)$, with $\langle M\rangle=M_c$ in Eq.~\eqref{eq:Mbar_def}, for
the monochromatic reference; $k_{{\rm uv},i}$ of
Sec.~\ref{sec:width_dependence} for an individual channel; and $k_{\rm
uv}^{\rm mix}$ of Eq.~\eqref{eq:Mbar_mix} for a multimodal row,
whether or not it is further combined with spin. It is never fixed at
the monochromatic value across a whole table: doing so would conflate
the genuine narrowing (or widening) of the Poisson cutoff itself,
which follows the population's own mean mass, with the suppression of
$S_\Phi(k)$ relative to that cutoff -- the two effects that
$\mathcal{T}$ and $R_f$ are meant to disentangle.

Operationally, $k_{\rm tr}$ is defined as the crossing scale between
the exact monochromatic suppression factor $S_\Phi^{\rm mono}(k)$,
computed numerically at the same $(M_c,\beta_f,a_\star)$ as the
population under study (e.g.\ Fig.~\ref{fig:sigw_SPhi_mono}), and a
power law $S_\Phi^{\rm tail}(k)=A\,k^{-4/3}$ fitted to the high-$k$
tail of that population's own suppression factor. The amplitude $A$
is obtained from a linear regression of $\ln S_\Phi(k)$ against
$\ln k$ over the decade $k\in[10^{-1.5}k_{\rm uv},\,10^{-0.5}k_{\rm
uv}]$, chosen to stay clear of residual features at $k_{\rm uv}$
itself while remaining deep enough into the universal regime for the
fit to be stable; $k_{\rm tr}$ then solves
\begin{equation}
S_\Phi^{\rm mono}(k_{\rm tr})=A\,k_{\rm tr}^{-4/3}.
\label{eq:ktr_def}
\end{equation}
This choice introduces no free parameter beyond the fitting window
above, and ties $k_{\rm tr}$ directly to the two asymptotic laws
already established in Sec.~\ref{sec:sigw_our_work} rather than to an
arbitrary percentage departure from the monochromatic prediction. For
a strictly monochromatic population, and more generally whenever
Eq.~\eqref{eq:ktr_def} admits no solution in $(0,k_{\rm uv}]$ --
because the population's suppression factor remains indistinguishable
from $S_\Phi^{\rm mono}(k)$ all the way to the Poisson cutoff -- we set
$\mathcal{T}\equiv1$ by convention. Each
extended or multimodal spectrum is then compared with the
monochromatic benchmark of the same $M_c$, $\beta_f$ and spin
configuration through the ratios
\begin{equation}
R_f\equiv\frac{f_{\rm peak}}{f_{\rm peak}^{\rm mono}},\qquad
R_\Omega\equiv\frac{\Omega_{\rm peak}h^2}{\Omega_{\rm peak}^{\rm mono}h^2},
\qquad
R_{\rm tot}\equiv\frac{\Omega_{\rm GW}^{\rm tot}h^2}
{\Omega_{\rm GW}^{\rm tot,\,mono}h^2},
\label{eq:sigw_ratios}
\end{equation}
and the shift $\Delta\mathcal{T}\equiv\mathcal{T}-1\le0$: the more
negative $\Delta\mathcal{T}$, the earlier (in $k$) the transition to
the universal, strongly suppressed tail occurs relative to the Poisson
cutoff.

\subsection{Effect of Mass Distributions}
\label{sec:sigw_mass_dist}

\begin{figure}[!htbp]
\centering
 \includegraphics[width=0.85\textwidth]{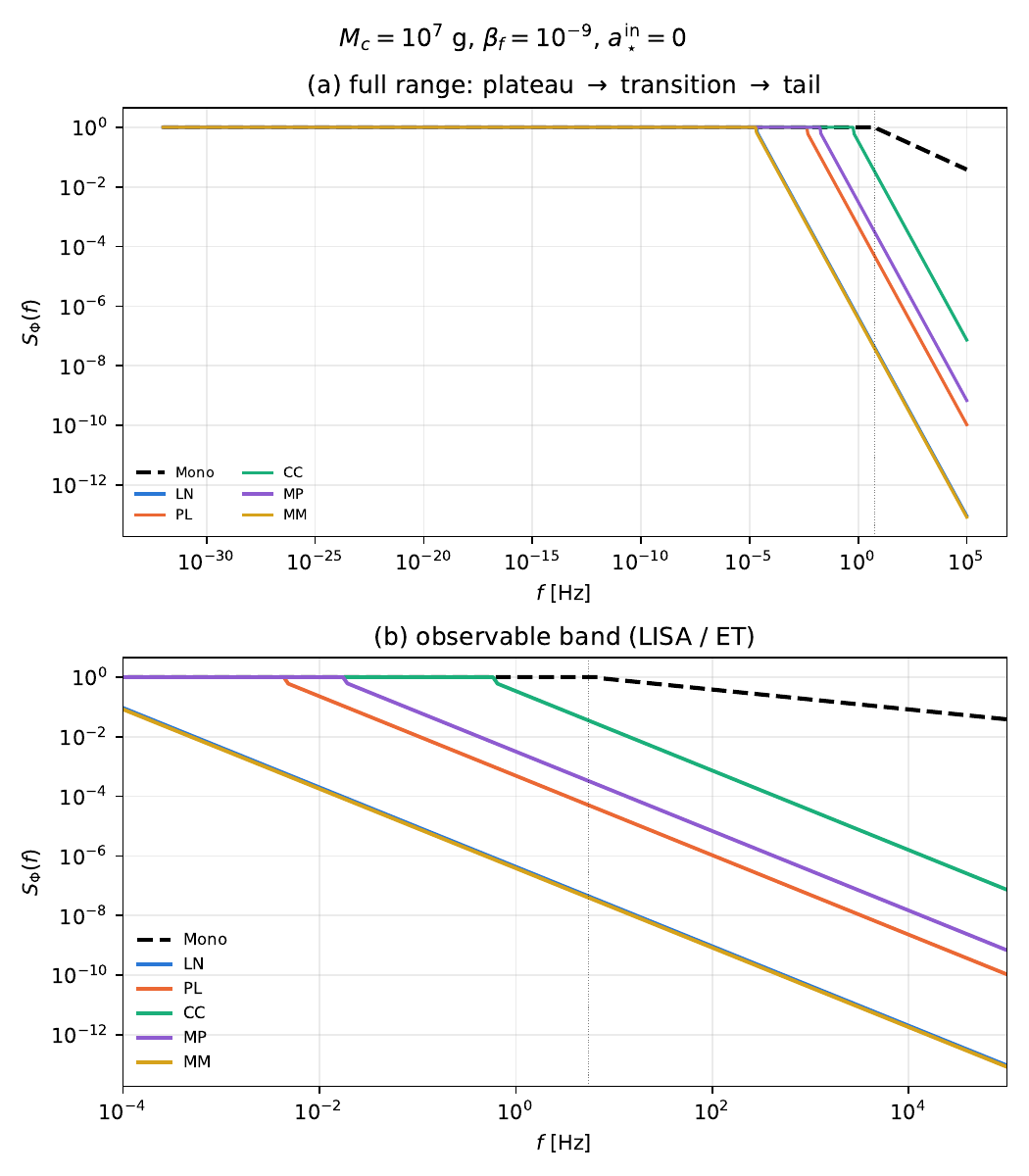}
\caption{Suppression factor $S_\Phi(f)$ for the monochromatic
population and the five mass distributions LN, PL, CC, MP and MM
(mass-weighted scheme), with $a_\star^{\rm in}=0$, $M_c=10^{7}$~g
and $\beta_f=10^{-9}$. Panel (a) shows the full accessible frequency
range, displaying the plateau$\to$~transition$\to$~universal-tail behaviour of the five extended/multimodal populations, contrasted with the milder, purely monochromatic decline ($k^{-1/3}$) of the dashed Mono reference; panel (b) zooms
on the frequency band relevant to LISA and the Einstein Telescope,
where the width-dependent ordering of the transition scales
established in Sec.~\ref{sec:sigw_mass_dist} -- critical collapse
closest to the monochromatic prediction, log-normal and the
multimodal mixture furthest from it, with metric preheating and the
power law in between -- is clearly visible. In both panels, the
vertical dotted line marks the Poisson cutoff frequency of the
non-rotating monochromatic reference population,
$f_{\rm uv}^{\rm mono}$ (Eq.~\eqref{eq:fuv}).}
\label{fig:sigw_SPhi_spin0}
\end{figure}

We begin with extended populations and keep the black holes
non-rotating, $a_\star^{\rm in}=0$, so that only the mass distribution
plays a role; Sec.~\ref{sec:sigw_spin_sensitivity} below isolates the
effect of spin separately, as a sensitivity study. Based on the width-dependent transition of
Sec.~\ref{sec:width_dependence}, the ratio $k_{w,i}/k_{\rm uv}$, and
hence the strength of the poltergeist suppression, is expected to
follow the extent of each channel's high-mass tail: critical collapse,
whose exponential cutoff keeps $M_{\rm in}$ close to $M_c$, should
remain closest to the monochromatic prediction, followed by metric
preheating and the power law, with the log-normal channel -- whose
support is formally unbounded -- showing the strongest suppression (Fig.~\ref{fig:sigw_SPhi_spin0}).
Quantitatively, the transition-scale ratio spans $\mathcal{T}=1.38\times10^{-2}$ (CC), $1.23\times10^{-3}$ (MP), $9.64\times10^{-4}$ (PL), down to $3.91\times10^{-6}$ (LN) (Table~\ref{tab:sigw_spin0}), with the corresponding peak-amplitude suppression $R_\Omega$ ranging from $5.18\times10^{-4}$ (CC) to $2.60\times10^{-20}$ (LN) relative to the monochromatic reference — a span of sixteen orders of magnitude driven entirely by the width of each channel's high-mass tail.

\begin{figure}[!htbp]
\centering
 \includegraphics[width=0.85\textwidth]{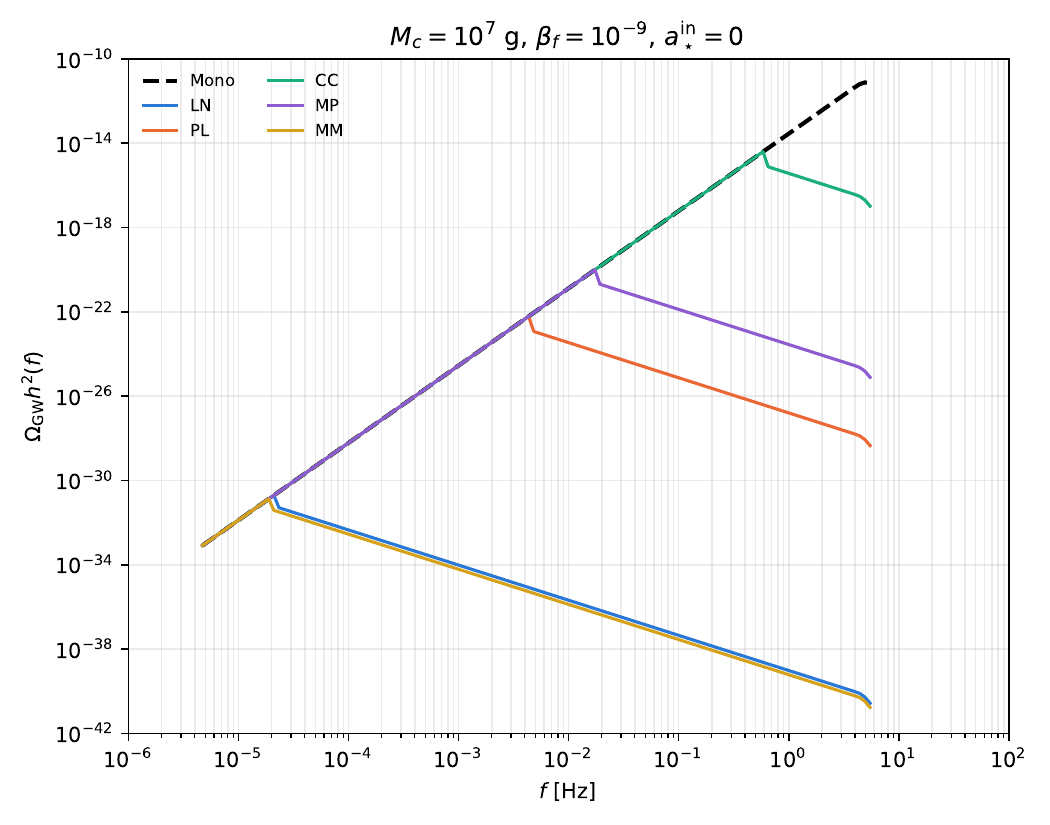}
\caption{Present-day induced spectrum $\Omega_{\rm GW}h^2(f)$ for the
five mass distributions with $a_\star^{\rm in}=0$, compared with the
monochromatic population (dashed line). For the LN and MM channels,
the resonant peak is pushed down to $f\sim2\times10^{-5}$~Hz, below the
detector band; throughout that band ($f\gtrsim10^{-4}$~Hz) the spectra of
these two channels are therefore pure suppression tails, with no
resonant peak left to observe (see Sec.~\ref{sec:sigw_discussion}). $M_c=10^{7}$~g and
$\beta_f=10^{-9}$; see Fig.~\ref{fig:sigw_landscape} for all six spectra -- the monochromatic population and the five mass distributions -- compared against planned-detector sensitivity curves.}
\label{fig:sigw_spectra_spin0}
\end{figure}

\begin{table}[!htbp]
\centering
\caption{Spectral observables of the induced background for the
monochromatic population and the five mass distributions, with
$a_\star^{\rm in}=0$. The ratios $R_f$, $R_\Omega$, $R_{\rm tot}$ and
the shift $\Delta\mathcal{T}$ are taken with respect to the
monochromatic case.}
\label{tab:sigw_spin0}
\small
\setlength{\tabcolsep}{3pt}
\begin{tabular}{lcccccccc}
\toprule
Distribution & $f_{\rm peak}$ [Hz] & $\Omega_{\rm peak}h^2$ &
$\mathcal{T}$ & $\Omega^{\rm tot}_{\rm GW}h^2$ & $R_f$ & $R_\Omega$ &
$R_{\rm tot}$ & $\Delta\mathcal{T}$ \\
\midrule
Mono & 4.936e+00 & 7.717e-12 & 1 & 3.765e-12 & 1 & 1 & 1 & 0 \\
\midrule
  LN & 2.097e-05 & 2.004e-31 & 3.91e-06 & 9.961e-32 & 4.25e-06 & 2.60e-20 & 2.65e-20 & -1.00e+00 \\
  PL & 4.336e-03 & 6.188e-23 & 9.64e-04 & 2.814e-23 & 8.78e-04 & 8.02e-12 & 7.47e-12 & -9.99e-01 \\
  CC & 5.851e-01 & 4.001e-15 & 1.38e-02 & 1.807e-15 & 1.19e-01 & 5.18e-04 & 4.80e-04 & -9.86e-01 \\
  MP & 1.734e-02 & 9.975e-21 & 1.23e-03 & 4.636e-21 & 3.51e-03 & 1.29e-09 & 1.23e-09 & -9.99e-01 \\
  MM & 1.885e-05 & 1.355e-31 & 3.05e-06 & 7.003e-32 & 3.82e-06 & 1.76e-20 & 1.86e-20 & -1.00e+00 \\  
\bottomrule
\end{tabular}
\end{table}

\subsection{Spectral Signature of the Multimodal Population}
\label{sec:sigw_mm}

\begin{figure}[!htbp]
\centering
 \includegraphics[width=0.85\textwidth]{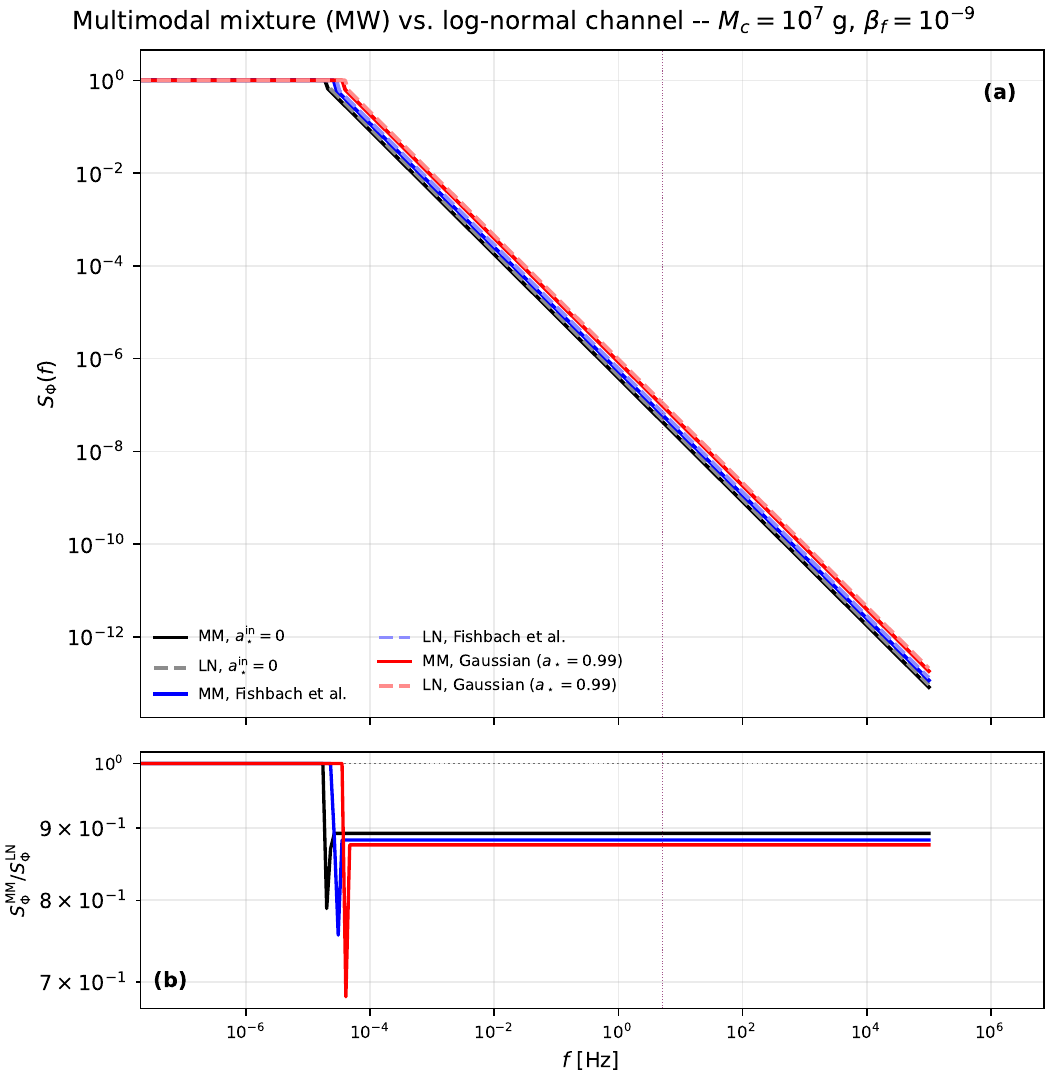}
\caption{Suppression factor $S_\Phi(f)$ of the multimodal population (mass-weighted scheme, solid) compared with the log-normal channel in isolation (dashed), for the three spin configurations used in this work: $a_\star^{\rm in}=0$ (black), Fishbach et al.\ (blue) and Gaussian, $a_\star=0.99$ (red) -- same colour convention as Fig.~\ref{fig:sigw_spectra_mono}. Panel (a): over this wide, many-decade frequency range the two channels remain nearly coincident at low and high $f$; a genuine but modest departure appears at the transition, visible here only as a slight broadening of the line width. Panel (b): the ratio $S_\Phi^{\rm MM}/S_\Phi^{\rm LN}$ makes this departure explicit -- a sharp dip to $0.79$, $0.76$ and $0.68$ for $a_\star^{\rm in}=0$, Fishbach et al.\ and the Gaussian configuration respectively, at $f\sim2$--$4\times10^{-5}$~Hz, followed by relaxation to a residual, roughly constant plateau of $11$--$13\%$ below the dotted unity line ($0.892$, $0.882$ and $0.875$ respectively) that persists up to the highest frequencies shown. This residual offset reflects the mixture's own Poisson cutoff $k_{\rm uv}^{\rm mix}$ (built from $\langle M\rangle_{\rm mix}$, Eq.~\eqref{eq:Mbar_mix}), which is close to but not identical to that of the log-normal channel alone, since $\alpha_{\rm LN}\approx0.7$ rather than $1$ under the fiducial MW weighting (Sec.~\ref{sec:mix_eqs}): only the asymptotic \emph{slope} of $S_\Phi^{\rm mix}(k)$, not its absolute normalization, is guaranteed to match the log-normal channel in isolation.}
\label{fig:sigw_mm_vs_ln}
\end{figure}

As anticipated in Sec.~\ref{sec:mix_eqs}, the asymptotic \emph{slope}
of $S_\Phi^{\rm mix}(k)$ as $k\to k_{\rm uv}$ matches that of the
log-normal channel alone, whatever the value of $\alpha_{\rm LN}>0$,
since the mixture's continuity equation is dominated by the
log-normal term at late times. This does not, however, fix the
mixture's own cutoff $k_{\rm uv}^{\rm mix}$: because
$\alpha_{\rm LN}\approx0.7$ rather than $1$ under the fiducial
mass-weighted (MW) scheme (Sec.~\ref{sec:mix_eqs}), $\langle
M\rangle_{\rm mix}$ is close to, but not identical to, $W_{\rm LN}$,
so the two channels' tails run parallel rather than overlapping
exactly -- a residual offset of order $10$--$20\%$ that
Fig.~\ref{fig:sigw_mm_vs_ln}(b) makes explicit. Around the transition itself, $f\sim2$--$4\times10^{-5}$~Hz,
the two channels differ more substantially, with a dip of the ratio to
$0.68$--$0.79$ depending on spin, as the same figure's panel (b)
shows. This multimodal mixture, built directly on the
individual-channel results above, is the central result of this work.

\begin{figure}[!htbp]
\centering
 \includegraphics[width=0.85\textwidth]{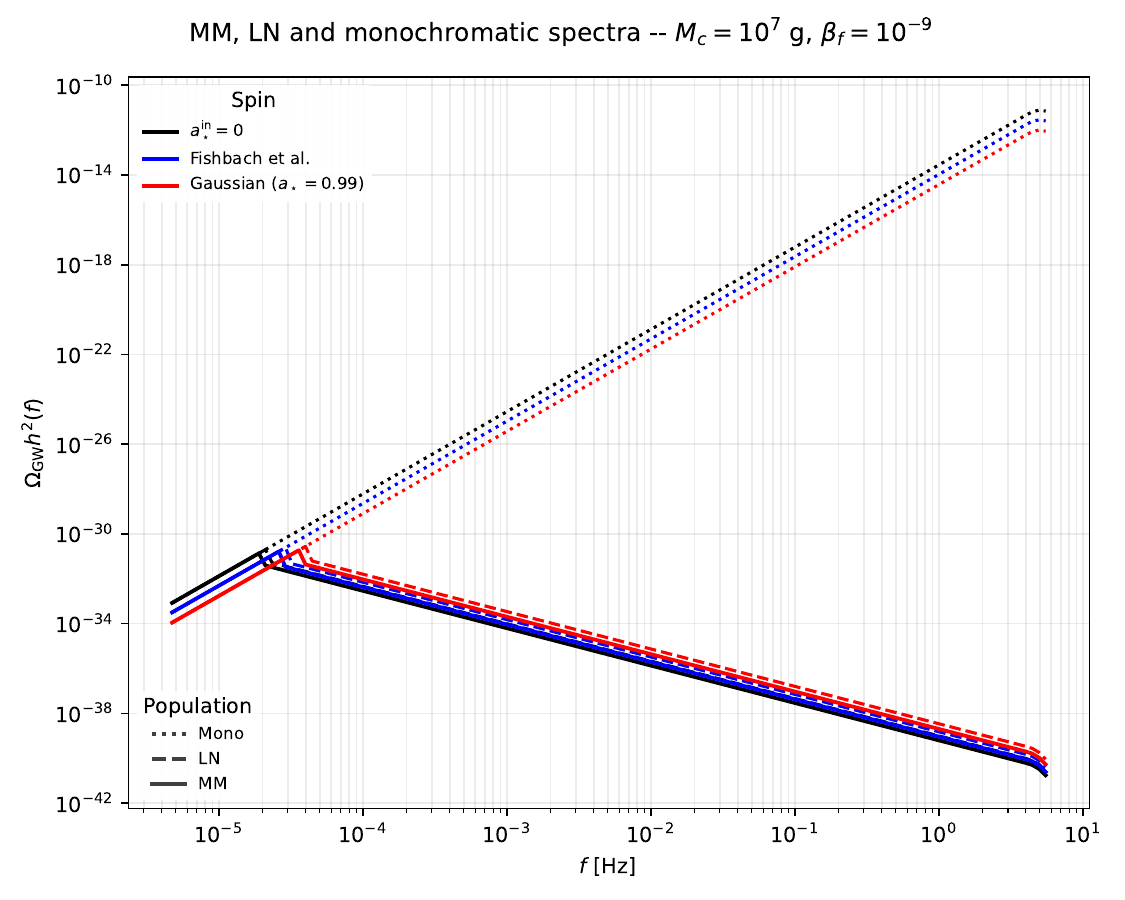}
\caption{Present-day induced spectrum $\Omega_{\rm GW}h^2(f)$ of the multimodal population (mass-weighted scheme, solid) for the three spin configurations used in this work, compared with the log-normal channel alone (dashed) and the monochromatic population (dotted) -- same colour convention as Fig.~\ref{fig:sigw_mm_vs_ln}. All populations rise as $f^{11/3}$ at low frequency; the extended channels (LN, MM) depart from the monochromatic prediction once their own width-dependent transition is reached, peaking earlier and relaxing onto a tail $\Omega_{\rm GW}\propto f^{11/3}\times f^{-16/3}=f^{-5/3}$, set by the universal $S_\Phi\propto f^{-4/3}$ of Eq.~\eqref{eq:SPhi_ext} on top of the unsuppressed monochromatic baseline ($S_\Phi^{\rm mono}=1$ below $f_{\rm uv}$), while the monochromatic curves continue rising up to their own Poisson cutoff $f_{\rm uv}$, beyond the domain of validity of the closed-form eMD$\to$RD peak formula. $M_c=10^{7}$~g and $\beta_f=10^{-9}$ throughout.}
\label{fig:sigw_mm_spectra}
\end{figure}

For completeness we show all three spin configurations (Fig.~\ref{fig:sigw_mm_spectra}); MM remains close to, and consistently below, the log-normal channel across all
three, as in Fig.~\ref{fig:sigw_mm_vs_ln}. The full four-channel
ordering is examined under spin separately in
Sec.~\ref{sec:sigw_spin_sensitivity}.

\paragraph{Sensitivity to the weighting scheme.}
All the multimodal results above use the mass-weighted fractions of
Sec.~\ref{sec:weighting_sensitivity}. We now compare them against the
equal-abundance and number-density-weighted schemes. Since
Eq.~\eqref{eq:rho_mix_linear} is linear in the $\alpha_i$, the
weighting scheme is expected to shift the amplitude and the location
of the transition region, while the asymptotic high-$k$ slope remains
fixed by the log-normal channel alone (Sec.~\ref{sec:mix_eqs}) as soon
as $\alpha_{\rm LN}>0$. Table~\ref{tab:sigw_schemes} bears this out and
establishes a strict, essentially spin-independent hierarchy
$\mathcal{T}_{\rm MW}<\mathcal{T}_{\rm EA}<\mathcal{T}_{\rm NW}$ and
$R_\Omega^{\rm MW}<R_\Omega^{\rm EA}<R_\Omega^{\rm NW}$, holding for
all three spin configurations. Moving from the fiducial MW scheme to
EA shifts the transition scale by a factor
$\mathcal{T}_{\rm EA}/\mathcal{T}_{\rm MW}\simeq3.4$ (3.40--3.44
across $a_\star^{\rm in}=0$, the Gaussian and the Fishbach et al.\
spin configurations) and relaxes the suppression amplitude by
$R_\Omega^{\rm EA}/R_\Omega^{\rm MW}\simeq1.1\times10^{2}$
(108.5--109.2), both ratios constant to better than $1\%$ across the
three spin configurations. Moving further to NW shifts the transition
scale by a substantially larger, and somewhat more spin-dependent,
factor, $\mathcal{T}_{\rm NW}/\mathcal{T}_{\rm MW}\sim(3.7$--$4.9)
\times10^{2}$, and relaxes the suppression amplitude by eight to nine
orders of magnitude, $R_\Omega^{\rm NW}/R_\Omega^{\rm MW}\sim
10^{8.8\text{--}9.3}$. This ordering follows directly from the
$\alpha_i$ of Sec.~\ref{sec:weighting_sensitivity}: EA redistributes
weight away from the log-normal channel ($\alpha_{\rm
LN}=0.697\to0.25$) toward the three narrower channels, while NW,
weighting by the inverse first mass moment
($\alpha_i\propto W_i^{-1}$), most strongly favours whichever channel
has the smallest $W_i$ under MW -- here the power-law channel, with
$\alpha_{\rm PL}^{\rm MW}\approx10^{-5}$ -- and correspondingly pushes
the mixture's transition scale and peak frequency toward the
characteristic mass scale of that channel. This is a statement about
\emph{position}, not amplitude: the NW-weighted mixture and the
isolated power-law channel of Table~\ref{tab:sigw_spin0} are built on
different mass grids -- the former on the common grid spanning the
full multimodal envelope, the latter on a grid dedicated to the
power-law channel alone -- so no quantitative amplitude comparison
between the two tables is implied or warranted here. The asymptotic
high-$k$ slope, by contrast, is confirmed numerically to remain fixed
at the log-normal value of Eq.~\eqref{eq:SPhi_ext} for any
$\alpha_{\rm LN}>0$, independently of the scheme chosen to fix the
remaining $\alpha_i$.

\begin{table}[!htbp]
\centering
\caption{Spectral observables of the induced background for the
multimodal population under the three weighting schemes of
Sec.~\ref{sec:weighting_sensitivity}: mass-weighted (MW, fiducial),
equal-abundance (EA) and number-density-weighted (NW). For each spin
configuration the ratios and the shift $\Delta\mathcal{T}$ are taken
with respect to the corresponding monochromatic case.}
\label{tab:sigw_schemes}
\small
\begin{tabular}{lcccccccc}
\toprule
Population & $f_{\rm peak}$ [Hz] & $\Omega_{\rm peak}h^2$ &
$\mathcal{T}$ & $\Omega^{\rm tot}_{\rm GW}h^2$ & $R_f$ & $R_\Omega$ &
$R_{\rm tot}$ & $\Delta\mathcal{T}$ \\
\midrule
\multicolumn{9}{l}{\textit{$a_\star^{\rm in}=0$}} \\
  Mono & 4.936e+00 & 7.717e-12 & 1 & 3.765e-12 & 1 & 1 & 1 & 0 \\
  MM (MW) & 1.885e-05 & 1.355e-31 & 3.05e-06 & 7.003e-32 & 3.82e-06 & 1.76e-20 & 1.86e-20 & -1.00e+00 \\
  MM (EA) & 6.777e-05 & 1.478e-29 & 1.04e-05 & 7.520e-30 & 1.37e-05 & 1.91e-18 & 2.00e-18 & -1.00e+00 \\
  MM (NW) & 6.642e-03 & 2.956e-22 & 1.49e-03 & 1.359e-22 & 1.35e-03 & 3.83e-11 & 3.61e-11 & -9.99e-01 \\
  \midrule
  \multicolumn{9}{l}{\textit{Gaussian ($a_\star^{\rm in}=0.99$)}} \\
  Mono & 4.936e+00 & 9.977e-13 & 1 & 4.904e-13 & 1 & 1 & 1 & 0 \\
  MM (MW) & 3.574e-05 & 1.873e-31 & 5.56e-06 & 9.014e-32 & 7.24e-06 & 1.88e-19 & 1.84e-19 & -1.00e+00 \\
  MM (EA) & 1.285e-04 & 2.042e-29 & 1.91e-05 & 9.880e-30 & 2.60e-05 & 2.05e-17 & 2.01e-17 & -1.00e+00 \\
  MM (NW) & 9.145e-03 & 1.264e-22 & 2.08e-03 & 5.932e-23 & 1.85e-03 & 1.27e-10 & 1.21e-10 & -9.98e-01 \\
  \midrule
  \multicolumn{9}{l}{\textit{Fishbach et al.}} \\
  Mono & 4.936e+00 & 2.858e-12 & 1 & 1.402e-12 & 1 & 1 & 1 & 0 \\
  MM (MW) & 2.596e-05 & 1.650e-31 & 3.94e-06 & 7.633e-32 & 5.26e-06 & 5.77e-20 & 5.44e-20 & -1.00e+00 \\
  MM (EA) & 9.332e-05 & 1.799e-29 & 1.34e-05 & 8.204e-30 & 1.89e-05 & 6.30e-18 & 5.85e-18 & -1.00e+00 \\
  MM (NW) & 7.389e-03 & 1.647e-22 & 1.71e-03 & 7.979e-23 & 1.50e-03 & 5.76e-11 & 5.69e-11 & -9.98e-01 \\
\bottomrule
\end{tabular}
\end{table}

\subsection{Effect of Spin: A Sensitivity Study}
\label{sec:sigw_spin_sensitivity}

Having established, in the non-rotating limit, how the suppression
factor depends on the shape of the mass distribution and on its
multimodal mixture, we now turn to spin. As discussed in
Sec.~\ref{sec:spin_eqs} and in the Introduction, the spin
distributions used here are not advanced as a prediction for how this
population came to rotate, but as benchmarks used to map the
sensitivity of the induced spectrum to the endpoint spin,
independently of whatever mechanism might set it. We first isolate
this effect for a monochromatic population, before combining it with
the extended mass distributions above.

\subsubsection{Monochromatic Population}
\label{sec:sigw_mono_spin}

\begin{figure}[!htbp]
\centering
 \includegraphics[width=0.85\textwidth]{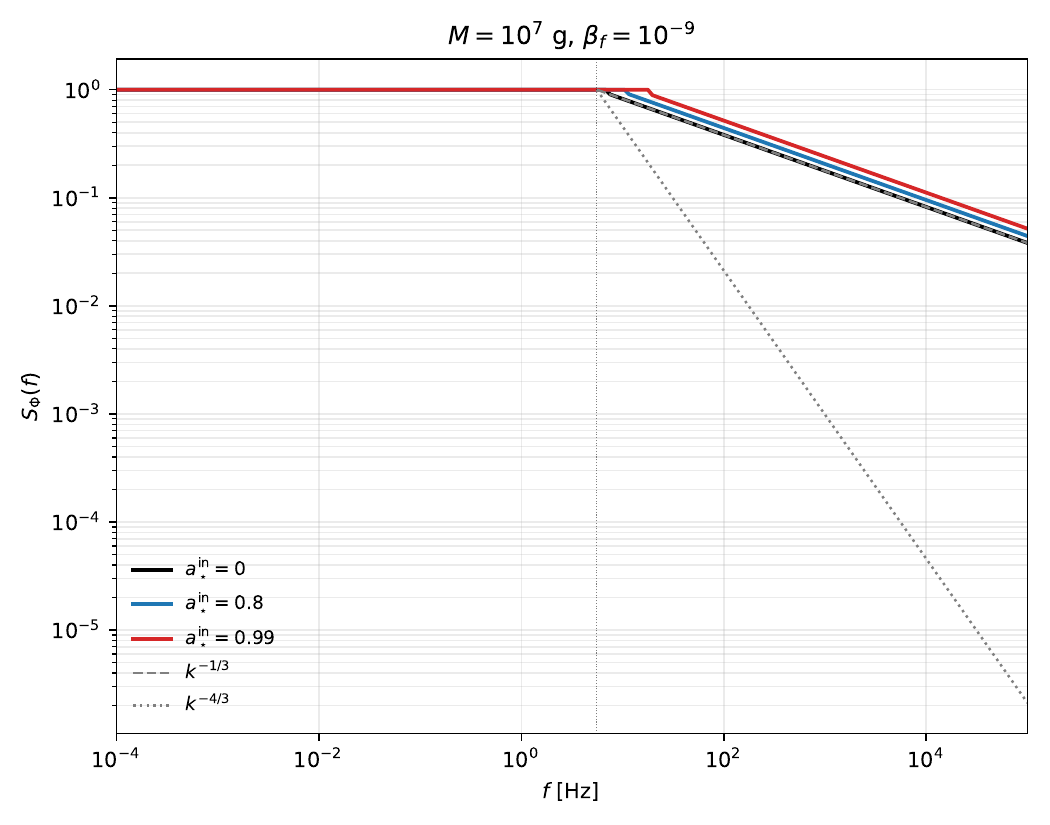}
\caption{Suppression factor $S_\Phi(f)$ (Eq.~\eqref{eq:SPhi_general})
for a monochromatic population with $M=10^{7}$~g and $\beta_f=10^{-9}$,
for the three benchmark spins $a_\star^{\rm in}=0$, $0.8$ and $0.99$.
The dashed and dotted lines show the asymptotic slopes $k^{-1/3}$ and
$k^{-4/3}$ of Eqs.~\eqref{eq:SPhi_mono}--\eqref{eq:SPhi_ext},
respectively. The vertical dotted line marks the Poisson cutoff
frequency $f_{\rm uv}$ for the non-rotating reference (Eq.~\eqref{eq:fuv}); the comoving cutoff $k_{\rm uv}$ depends only on $M$ and
$\beta_f$, held fixed across the three spins, and the resulting
percent-level spread in the present-day $f_{\rm uv}$ across spins
(Table~\ref{tab:sigw_freq_today}, Sec.~\ref{sec:spin_eqs}) is too
small to resolve at this figure's scale; the three spins coincide
below this scale and only diverge beyond it, consistent with
Sec.~\ref{sec:sigw_mono_spin}.}
\label{fig:sigw_SPhi_mono}
\end{figure}

We isolate the effect of the spin on the suppression factor of a
single population of black holes, at fixed $M_c$ and $\beta_f$.
Following the spin-extended treatment of Sec.~\ref{sec:spin_eqs},
raising $a_\star^{\rm in}$
shortens the total evaporation lifetime and is expected to push the
transition scale $k_{\rm spin}$ towards higher $k$, without altering the asymptotic slope $S_\Phi\propto k^{-1/3}$ of Eq.~\eqref{eq:SPhi_mono}, as confirmed qualitatively by Fig.~\ref{fig:sigw_SPhi_mono}: a strictly monochromatic population, even a spinning one, evaporates with no spread in lifetimes and therefore never acquires the extended-population tail of Eq.~\eqref{eq:SPhi_ext} ($\mathcal{T}$ is accordingly not meaningful here, see note to Table~\ref{tab:sigw_mono}).

\begin{figure}[!htbp]
\centering
 \includegraphics[width=0.85\textwidth]{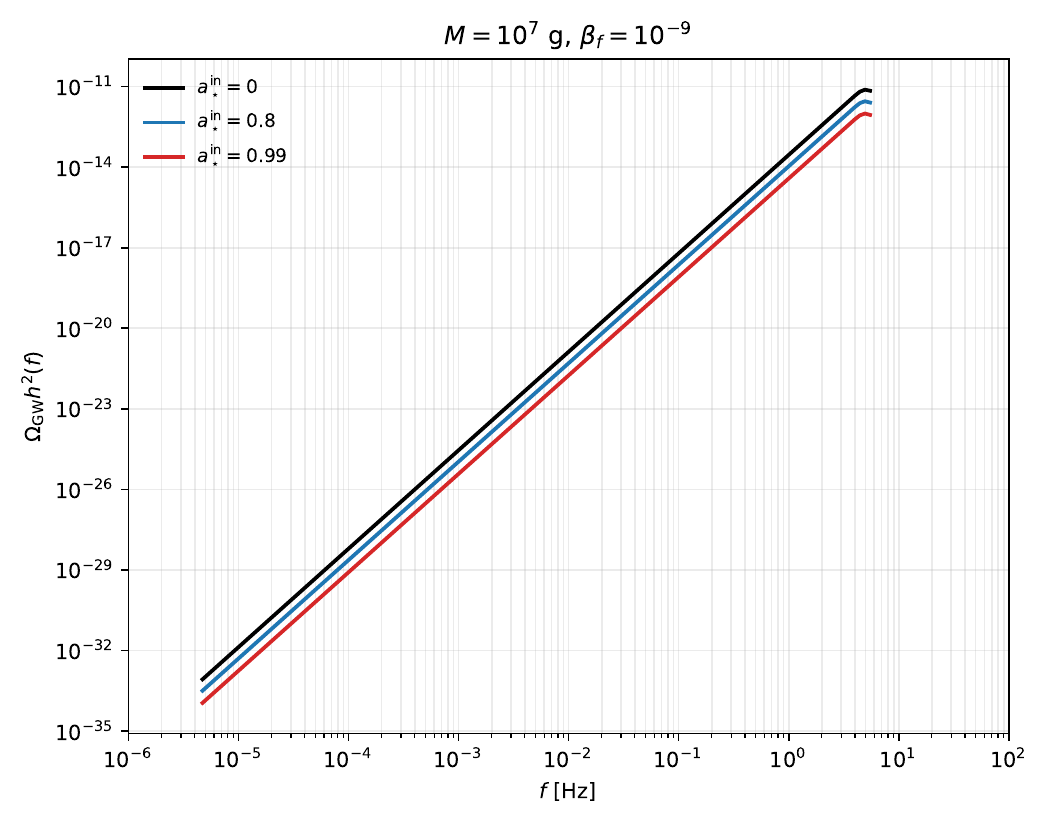}
\caption{Present-day induced spectrum $\Omega_{\rm GW}h^2(f)$ for a
monochromatic population with $M=10^{7}$~g and $\beta_f=10^{-9}$, for
the three benchmark spins $a_\star^{\rm in}=0$ (black), $0.8$ (blue)
and $0.99$ (red). Within the domain of validity of the eMD$\to$RD
resonant-peak formula, $k_{\rm eq} < k \le k_{\rm uv}$, the three
spectra share the same shape and the same peak frequency ($R_f=1$,
Table~\ref{tab:sigw_mono}), since the Poisson-suppression factor
$S_\Phi(k)$ equals unity for all three spins throughout this range at
the present benchmark (its spin dependence only setting in at $k$
beyond $k_{\rm uv}$, outside the window where the closed-form peak
applies). Their heights, however, differ substantially: the
closed-form eMD$\to$RD baseline itself is evaluated along each spin's
own evaporation trajectory and is sensitive to the resulting shorter
eMD phase (larger $k_{\rm eva}/k_{\rm uv}$) and, to a lesser extent, to
the shifts in $k_{\rm uv}$ and $g_\star(T_{\rm fin})$, so that $\Omega_{\rm
peak}h^2$ and $\Omega_{\rm GW}^{\rm tot}h^2$ drop by a factor of
$\sim\!2.7$ at $a_\star^{\rm in}=0.8$ and $\sim\!7.7$ at
$a_\star^{\rm in}=0.99$ relative to the non-rotating case
($R_\Omega=R_{\rm tot}\simeq0.37$ and $0.13$, respectively;
Table~\ref{tab:sigw_mono}).}
\label{fig:sigw_spectra_mono}
\end{figure}

The induced spectrum itself (Fig.~\ref{fig:sigw_spectra_mono}) shows a
complementary, but only partial, echo of this result: because
$S_\Phi(k)$ remains pinned at unity for all three spins throughout the
formula's domain of validity, $k_{\rm eq}<k\le k_{\rm uv}$, the
suppression factor itself contributes no spin dependence in this
window, and the peak frequency is correspondingly left unchanged to
the precision quoted ($R_f=1$, Table~\ref{tab:sigw_mono}). The
resonant-peak amplitude is a different matter: the closed-form
eMD$\to$RD baseline of Sec.~\ref{sec:poltergeist} is evaluated along
each spin's own evaporation trajectory, through $k_{\rm uv}$,
$k_{\rm eva}/k_{\rm uv}$ and $g_\star(T_{\rm fin})$, all of which shift
with $a_\star^{\rm in}$ (Sec.~\ref{sec:spin_eqs}). The dominant effect
is the shorter eMD phase of the faster-evaporating spinning population,
which raises $k_{\rm eva}/k_{\rm uv}$ by factors of $1.19$ and $1.43$ at
$a_\star^{\rm in}=0.8$ and $0.99$, while the closed-form peak scales as
$\Omega_{\rm peak}\propto(k_{\rm eva}/k_{\rm uv})^{-17/3}$; the
percent-level shift of $k_{\rm uv}$ itself plays only a minor role. Numerically, $\Omega_{\rm
peak}h^2$ and $\Omega_{\rm GW}^{\rm tot}h^2$ drop by a factor of
$\sim\!2.7$ at $a_\star^{\rm in}=0.8$ and $\sim\!7.7$ at
$a_\star^{\rm in}=0.99$ relative to the non-rotating case
($R_\Omega=R_{\rm tot}\simeq0.37$ and $0.13$, respectively;
Table~\ref{tab:sigw_mono}).

\begin{table}[!htbp]
\centering
\caption{Monochromatic population ($M=10^{7}$~g, $\beta_f=10^{-9}$) for
the three initial spins considered in this work: peak frequency, peak
amplitude, transition scale $\mathcal{T}=k_{\rm tr}/k_{\rm uv}$ and
integrated energy density of the induced spectrum, together with the
ratios $R_f$, $R_\Omega$, $R_{\rm tot}$ and the shift
$\Delta\mathcal{T}$ taken with respect to the non-rotating case.
$\mathcal{T}=1$ for all three rows here, consistent with the general
convention of Eq.~\eqref{eq:ktr_def}: $S_\Phi$ never departs from the
monochromatic plateau before $k_{\rm uv}$ for any of the three spins
at this benchmark. The $a_\star^{\rm in}=0.8$ and $0.99$ rows share
their $f_{\rm peak}$, $\Omega_{\rm peak}h^2$ and $\Omega^{\rm
tot}_{\rm GW}h^2$ with the Mono row of Tables~\ref{tab:sigw_fishbach}
and~\ref{tab:sigw_gaussian}, respectively, but not their $R_\Omega$ and
$R_{\rm tot}$: there, the Mono row is each table's own same-spin
baseline and is trivially unity by construction (see the note to those
tables), whereas here $R_\Omega$ and $R_{\rm tot}$ are measured
against the non-rotating population and so quantify the suppression
from spin alone.}
\label{tab:sigw_mono}
\small
\begin{tabular}{ccccccccc}
\toprule
$a_\star^{\rm in}$ & $f_{\rm peak}$ [Hz] & $\Omega_{\rm peak}h^2$ &
$\mathcal{T}$ & $\Omega^{\rm tot}_{\rm GW}h^2$ & $R_f$ & $R_\Omega$ &
$R_{\rm tot}$ & $\Delta\mathcal{T}$ \\
\midrule
0 & 4.936e+00 & 7.717e-12 & 1 & 3.765e-12 & 1 & 1 & 1 & 0 \\
0.8 & 4.936e+00 & 2.858e-12 & 1.00e+00 & 1.402e-12 & 1.00e+00 & 3.70e-01 & 3.72e-01 & +0.00e+00 \\
0.99 & 4.936e+00 & 9.977e-13 & 1.00e+00 & 4.904e-13 & 1.00e+00 & 1.29e-01 & 1.30e-01 & +0.00e+00 \\
\bottomrule
\end{tabular}
\end{table}

\subsubsection{Combined Mass and Spin Distributions}
\label{sec:sigw_mass_spin}

\begin{figure}[!htbp]
\centering
 \includegraphics[width=0.85\textwidth]{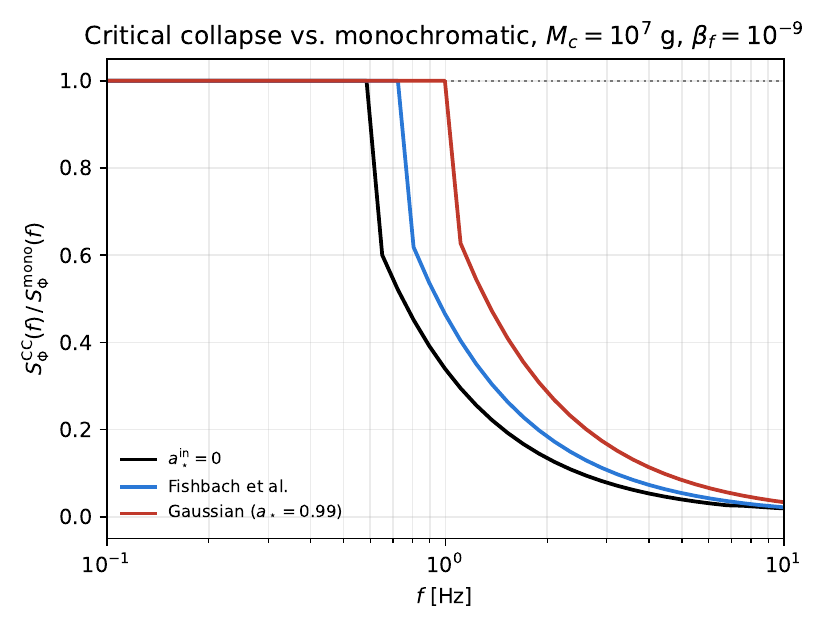}
\caption{Ratio $S_\Phi^{\rm CC}(f)/S_\Phi^{\rm mono}(f)$ for the
critical-collapse channel alone, at the three benchmark spins used
throughout this work ($a_\star^{\rm in}=0$, black; Fishbach et al.,
blue; Gaussian, red -- same colour convention as
Fig.~\ref{fig:sigw_mm_vs_ln}), zoomed on the decihertz--Hz band around
$f_{\rm peak}^{\rm CC}$ where critical collapse alone approaches the
sensitivity of BBO and DECIGO (Sec.~\ref{sec:sigw_freq_today}); the
horizontal dotted line marks the monochromatic reference at unity,
evaluated at the matching spin in each case. Critical collapse is the
only channel for which this ratio departs visibly from unity within an
observationally relevant band -- its transition scale $\mathcal{T}$ is
the largest of the four channels for $a_\star^{\rm in}=0$ and for the
Fishbach et al.\ profile (Tables~\ref{tab:sigw_spin0}
and~\ref{tab:sigw_fishbach}), and is overtaken only by metric
preheating for the Gaussian spin (Table~\ref{tab:sigw_gaussian}) --
making explicit the competition between
the mass-driven transition scale $k_{w,\rm CC}$
(Sec.~\ref{sec:width_dependence}) and the spin-driven scale
$k_{\rm spin}$ (Sec.~\ref{sec:spin_eqs}) that underlies the
$\mathcal{T}_{\rm MP}>\mathcal{T}_{\rm CC}$ rank exchange noted above
for the Gaussian configuration.}
\label{fig:sigw_cc_ratio}
\end{figure}

\begin{figure}[!htbp]
\centering
 \includegraphics[width=0.85\textwidth]{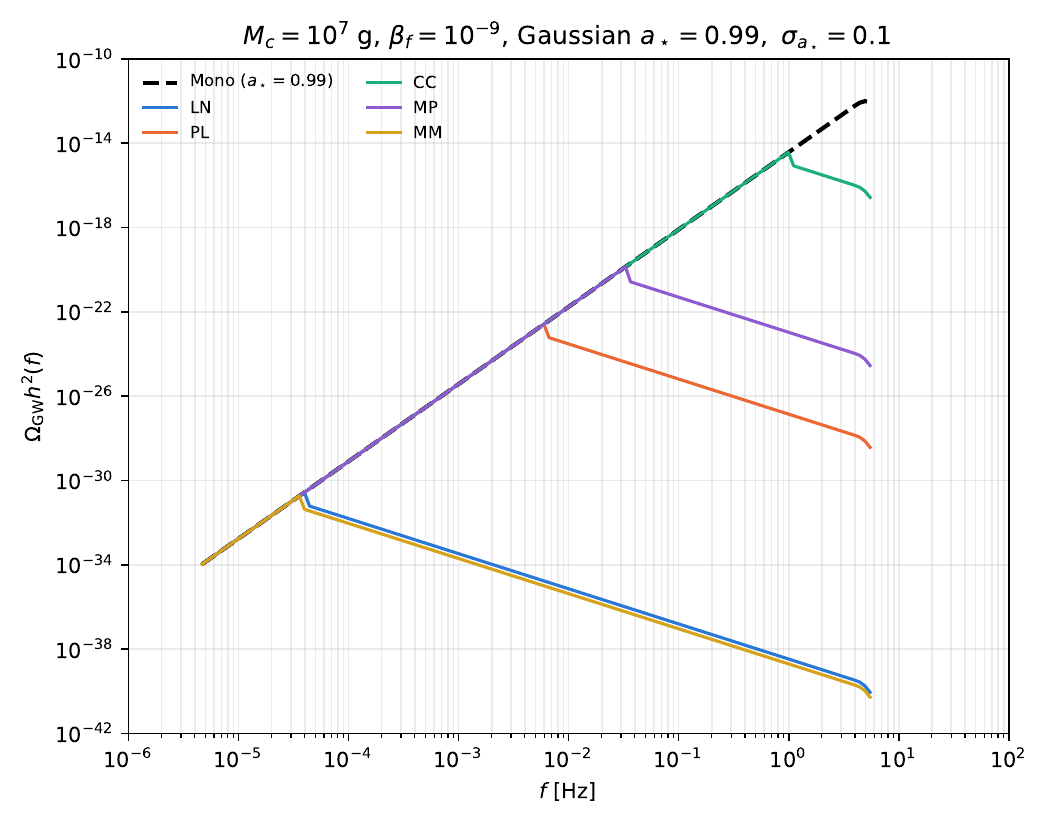}
\caption{Same as Fig.~\ref{fig:sigw_spectra_spin0} for a Gaussian spin
distribution centred at $a_\star=0.99$ with $\sigma_{a_\star}=0.1$,
compared with the monochromatic population with $a_\star^{\rm in}=0.99$
(dashed line).}
\label{fig:sigw_gaussian}
\end{figure}

\begin{figure}[!htbp]
\centering
 \includegraphics[width=0.85\textwidth]{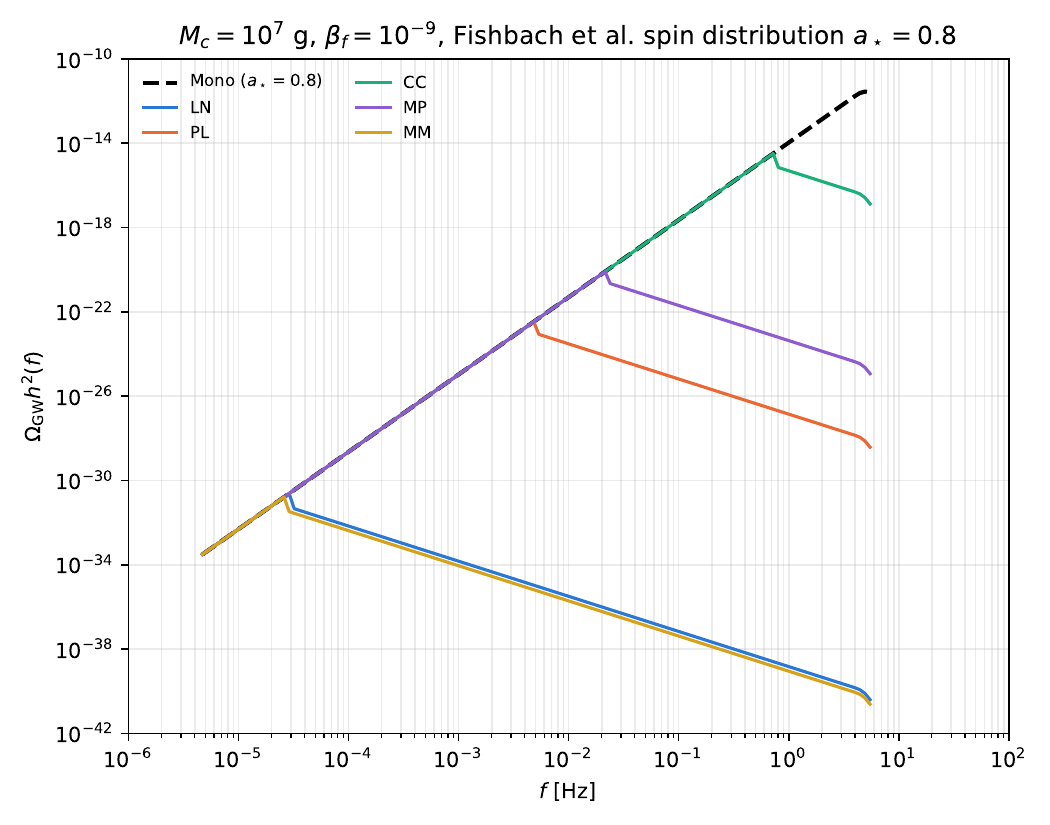}
\caption{Same as Fig.~\ref{fig:sigw_spectra_spin0} for the spin
distribution of Fishbach et al.~\cite{fishbach2017ligo}, compared with
the monochromatic population with $a_\star^{\rm in}=0.8$ (dashed
line).}
\label{fig:sigw_fishbach}
\end{figure}

We finally let the black holes rotate and combine each mass function
with a distribution of initial spins, using the same two benchmark
profiles as in Sec.~\ref{sec:spin_dist}; (Figs.~\ref{fig:sigw_gaussian} and~\ref{fig:sigw_fishbach}). The suppression-amplitude
hierarchy $R_\Omega$: CC $>$ MP $>$ PL $>$ LN, established in
Sec.~\ref{sec:sigw_mass_dist} for $a_\star^{\rm in}=0$, persists
unchanged under both spin configurations
(Tables~\ref{tab:sigw_gaussian}--\ref{tab:sigw_fishbach}). The
transition-scale ordering $\mathcal{T}$ is likewise preserved under the
Fishbach et al.\ profile, but not under the more extreme Gaussian spin,
where critical collapse and metric preheating exchange rank
($\mathcal{T}_{\rm MP}>\mathcal{T}_{\rm CC}$,
Table~\ref{tab:sigw_gaussian}; see also Fig.~\ref{fig:sigw_cc_ratio}), even though their $R_\Omega$ ordering does not (Tables~\ref{tab:sigw_gaussian}--\ref{tab:sigw_fishbach}).

\begin{table}[!htbp]
\centering
\caption{Same as Table~\ref{tab:sigw_spin0} for the Gaussian spin
distribution ($a_\star=0.99$, $\sigma_{a_\star}=0.1$). The ratios are
taken with respect to the monochromatic case $a_\star^{\rm in}=0.99$,
so the Mono row below is this table's own baseline and trivially has
$\mathcal{T}=R_f=R_\Omega=R_{\rm tot}=1$ and $\Delta\mathcal{T}=0$ by
construction, even though it is the same population as the
$a_\star^{\rm in}=0.99$ row of Table~\ref{tab:sigw_mono}: $f_{\rm
peak}$, $\Omega_{\rm peak}h^2$ and $\Omega^{\rm tot}_{\rm GW}h^2$
agree between the two rows, but $R_\Omega$ and $R_{\rm tot}$ do not,
since Table~\ref{tab:sigw_mono} instead measures this population's
suppression relative to the non-rotating monochromatic reference.}
\label{tab:sigw_gaussian}
\small
\begin{tabular}{lcccccccc}
\toprule
Distribution & $f_{\rm peak}$ [Hz] & $\Omega_{\rm peak}h^2$ &
$\mathcal{T}$ & $\Omega^{\rm tot}_{\rm GW}h^2$ & $R_f$ & $R_\Omega$ &
$R_{\rm tot}$ & $\Delta\mathcal{T}$ \\
\midrule
Mono & 4.936e+00 & 9.977e-13 & 1 & 4.904e-13 & 1 & 1 & 1 & 0 \\
\midrule
LN & 3.976e-05 & 2.769e-31 & 7.23e-06 & 1.318e-31 & 8.06e-06 & 2.78e-19 & 2.69e-19 & -1.00e+00 \\
PL & 5.970e-03 & 2.647e-23 & 1.38e-03 & 1.267e-23 & 1.21e-03 & 2.65e-11 & 2.58e-11 & -9.99e-01 \\
CC & 9.971e-01 & 3.740e-15 & 1.82e-03 & 1.755e-15 & 2.02e-01 & 3.75e-03 & 3.58e-03 & -9.98e-01 \\
MP & 3.288e-02 & 1.379e-20 & 2.32e-03 & 6.301e-21 & 6.66e-03 & 1.38e-08 & 1.28e-08 & -9.98e-01 \\
MM & 3.574e-05 & 1.873e-31 & 5.56e-06 & 9.014e-32 & 7.24e-06 & 1.88e-19 & 1.84e-19 & -1.00e+00 \\
\bottomrule
\end{tabular}
\end{table}

\begin{table}[!htbp]
\centering
\caption{Same as Table~\ref{tab:sigw_spin0} for the spin distribution
of Fishbach et al. The ratios are taken with respect to the
monochromatic case $a_\star^{\rm in}=0.8$, so the Mono row below is
this table's own baseline and trivially has
$\mathcal{T}=R_f=R_\Omega=R_{\rm tot}=1$ and $\Delta\mathcal{T}=0$ by
construction, even though it is the same population as the
$a_\star^{\rm in}=0.8$ row of Table~\ref{tab:sigw_mono}: $f_{\rm
peak}$, $\Omega_{\rm peak}h^2$ and $\Omega^{\rm tot}_{\rm GW}h^2$
agree between the two rows, but $R_\Omega$ and $R_{\rm tot}$ do not,
since Table~\ref{tab:sigw_mono} instead measures this population's
suppression relative to the non-rotating monochromatic reference.}
\label{tab:sigw_fishbach}
\small
\begin{tabular}{lcccccccc}
\toprule
Distribution & $f_{\rm peak}$ [Hz] & $\Omega_{\rm peak}h^2$ &
$\mathcal{T}$ & $\Omega^{\rm tot}_{\rm GW}h^2$ & $R_f$ & $R_\Omega$ &
$R_{\rm tot}$ & $\Delta\mathcal{T}$ \\
\midrule
Mono & 4.936e+00 & 2.858e-12 & 1 & 1.402e-12 & 1 & 1 & 1 & 0 \\
\midrule
  LN & 2.888e-05 & 2.440e-31 & 5.09e-06 & 1.107e-31 & 5.85e-06 & 8.54e-20 & 7.90e-20 & -1.00e+00 \\
  PL & 4.823e-03 & 3.448e-23 & 1.13e-03 & 1.704e-23 & 9.77e-04 & 1.21e-11 & 1.22e-11 & -9.99e-01 \\
  CC & 7.241e-01 & 3.296e-15 & 6.18e-03 & 1.535e-15 & 1.47e-01 & 1.15e-03 & 1.09e-03 & -9.94e-01 \\
  MP & 2.146e-02 & 8.217e-21 & 1.61e-03 & 4.159e-21 & 4.35e-03 & 2.87e-09 & 2.97e-09 & -9.98e-01 \\
  MM & 2.596e-05 & 1.650e-31 & 3.94e-06 & 7.633e-32 & 5.26e-06 & 5.77e-20 & 5.44e-20 & -1.00e+00 \\
\bottomrule
\end{tabular}
\end{table}

\section{Observational Signatures of the SIGW Background}
\label{sec:sigw_signatures}

\subsection{Present-Day Frequency and Detector Sensitivity}
\label{sec:sigw_freq_today}

\begin{table}[!htbp]
\centering
\caption{Present-day peak frequency and amplitude of the induced
spectrum for the monochromatic populations and the multimodal
population (MW scheme), for the three spin configurations, together
with the relevant Poisson cutoff frequency $f_{\rm uv}$
(Eq.~\eqref{eq:fuv}).}
\label{tab:sigw_freq_today}
\begin{tabular}{lccc}
\toprule
Population & $f_{\rm peak}$ [Hz] & $\Omega_{\rm peak}h^2$ & $f_{\rm uv}$ [Hz] \\
\midrule
Mono, $a_\star^{\rm in}=0$    & 4.936e+00 & 7.717e-12 & 5.552 \\
Mono, $a_\star^{\rm in}=0.8$  & 4.936e+00 & 2.858e-12 & 5.522  \\
Mono, $a_\star^{\rm in}=0.99$ & 4.936e+00 & 9.977e-13 & 5.512  \\
\midrule
MM, $a_\star^{\rm in}=0$      & 1.885e-05 & 1.355e-31 & 5.054  \\
MM, Fishbach et al.           & 2.596e-05 & 1.650e-31 & 5.054  \\
MM, Gaussian                  & 3.574e-05 & 1.873e-31 & 5.053  \\
\bottomrule
\end{tabular}
\end{table}

\begin{figure}[!htbp]
\centering
\includegraphics[width=0.85\textwidth]{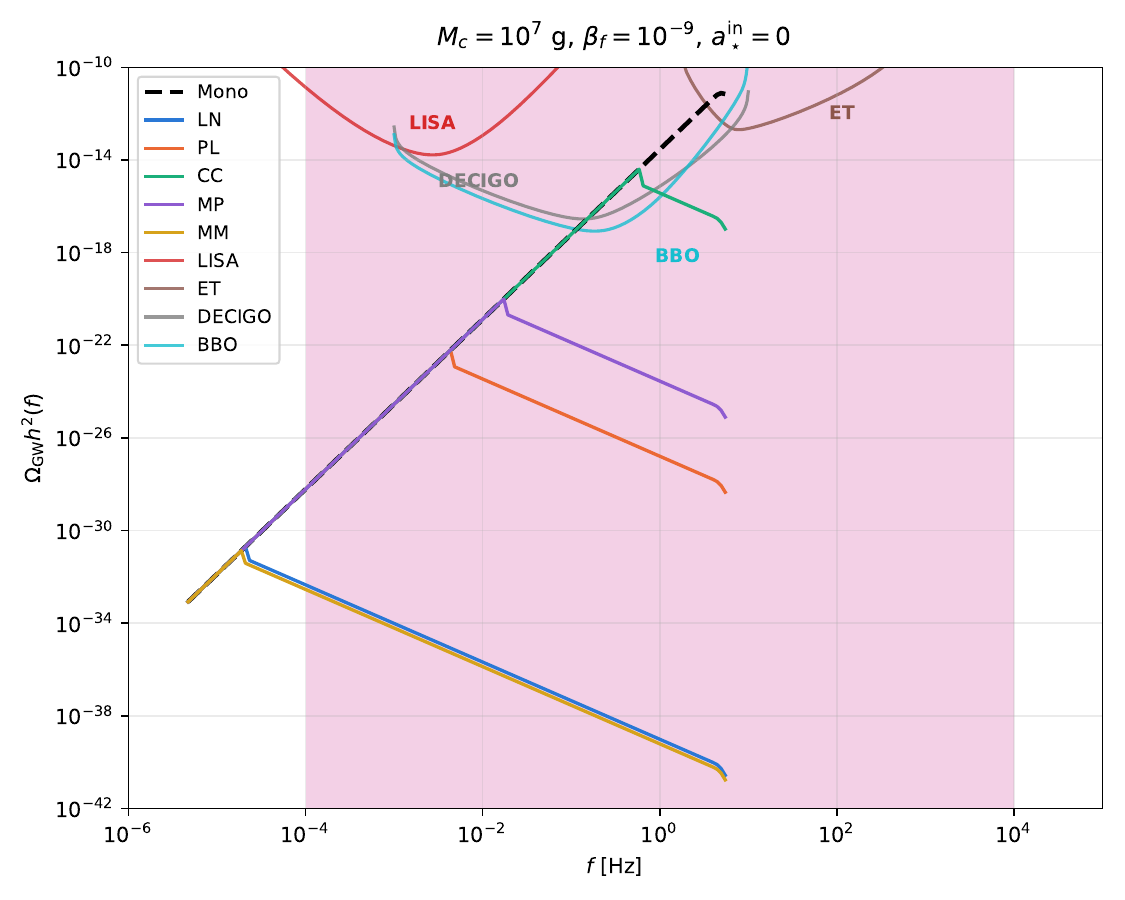}
\caption{Present-day spectra $\Omega_{\rm GW}h^2(f)$ of the monochromatic population and the four individual mass-distribution channels (LN, PL, CC, MP), together with their multimodal (mass-weighted) combination, for $a_\star^{\rm in}=0$, compared with the projected power-law-integrated sensitivity curves of LISA~\cite{amaroseoane2017lisa, schmitz2021new}, the Einstein Telescope~\cite{punturo2010einstein, hild2011sensitivity}, DECIGO~\cite{kawamura2011decigo, schmitz2021new} and BBO~\cite{crowder2005bbo, schmitz2021new}. The magenta band marks the combined frequency range spanned by these four sensitivity curves, $10^{-4}\lesssim f/{\rm Hz}\lesssim10^{4}$, as a visual reference for which of the six spectra pass anywhere near a planned detector; it is not itself a sensitivity threshold.}
\label{fig:sigw_landscape}
\end{figure}

\begin{figure}[!htbp]
\centering
\includegraphics[width=0.85\textwidth]{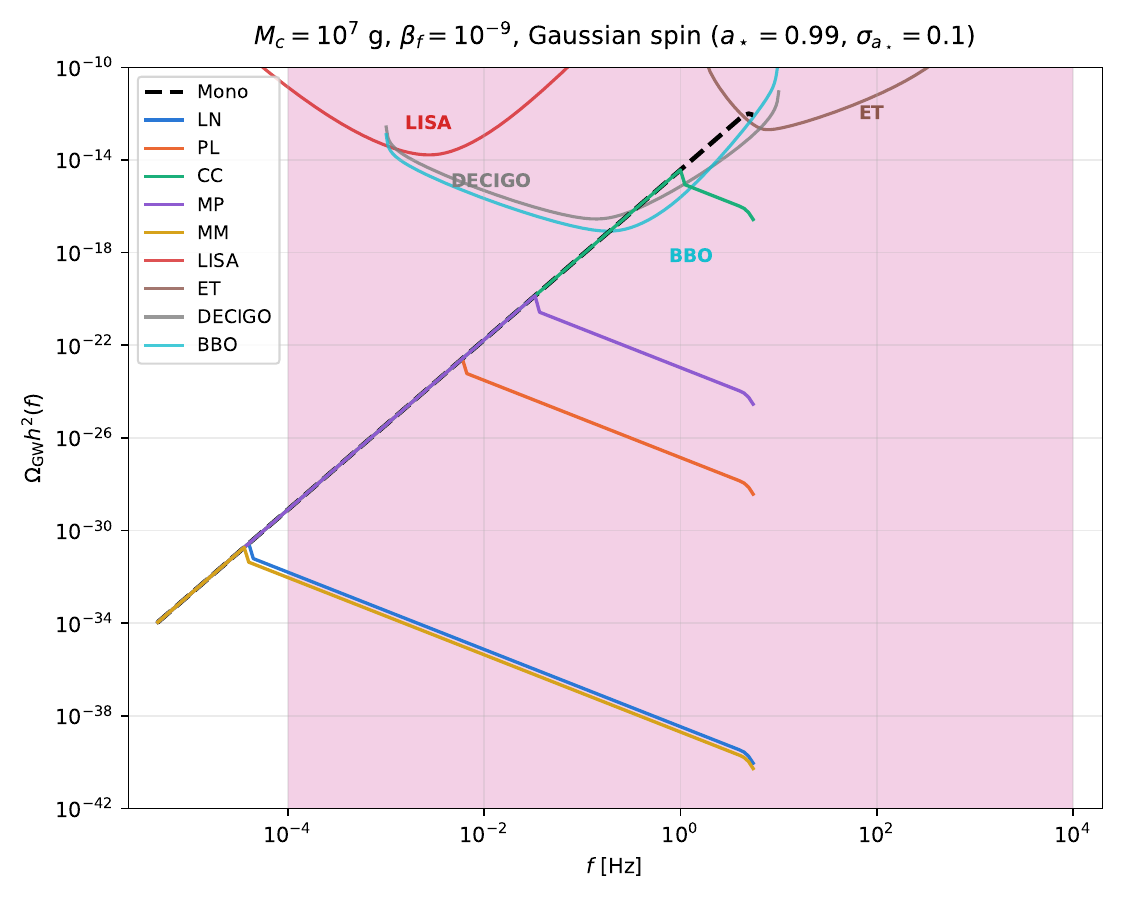}
\caption{Same as Fig.~\ref{fig:sigw_landscape}, for the Gaussian spin
distribution ($a_\star=0.99$, $\sigma_{a_\star}=0.1$), normalized to the
monochromatic population with $a_\star^{\rm in}=0.99$. Shading as in
Fig.~\ref{fig:sigw_landscape}.}
\label{fig:sigw_landscape_gaussian}
\end{figure}

\begin{figure}[!htbp]
\centering
\includegraphics[width=0.85\textwidth]{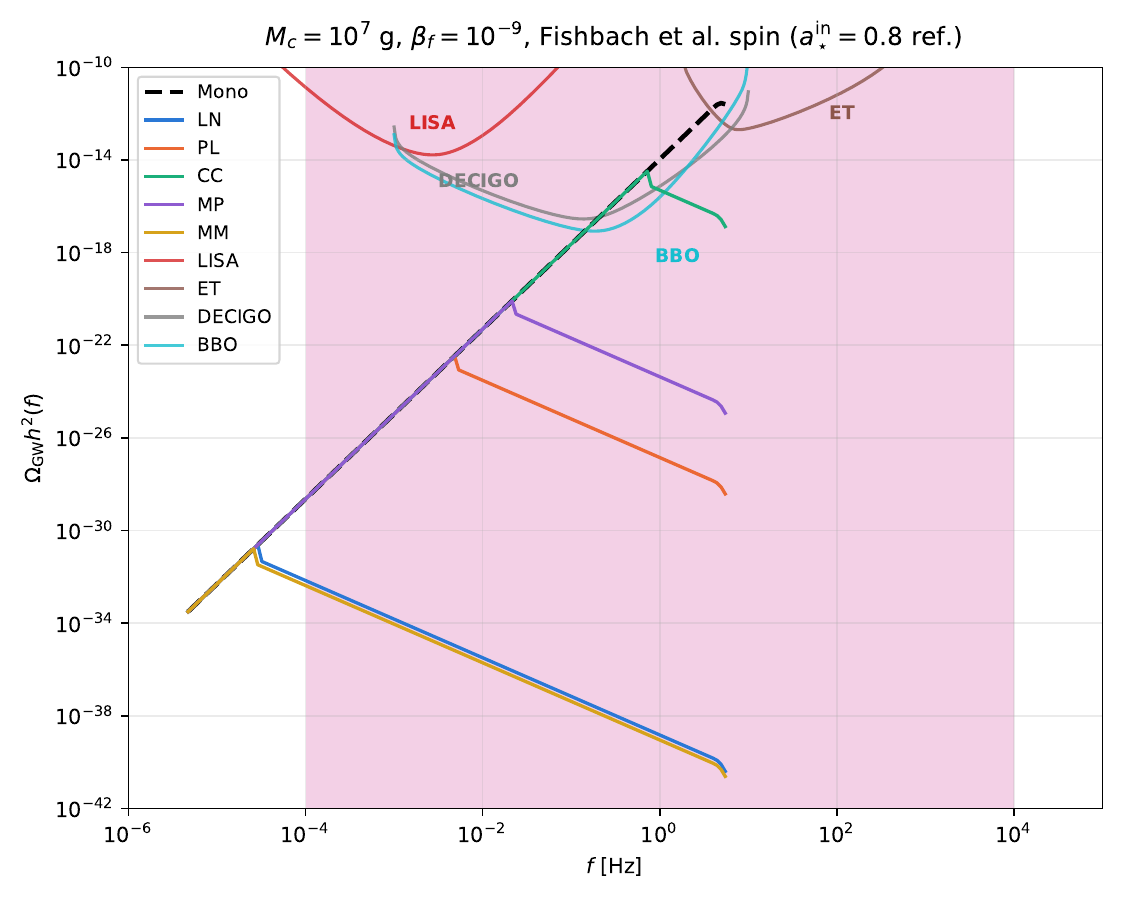}
\caption{Same as Fig.~\ref{fig:sigw_landscape}, for the spin distribution
of Fishbach et al.~\cite{fishbach2017ligo} (reference $a_\star^{\rm
in}=0.8$), normalized to the monochromatic population with $a_\star^{\rm
in}=0.8$. Shading as in Fig.~\ref{fig:sigw_landscape}.}
\label{fig:sigw_landscape_fishbach}
\end{figure}

\begin{figure}[!htbp]
\centering
\includegraphics[width=0.85\textwidth]{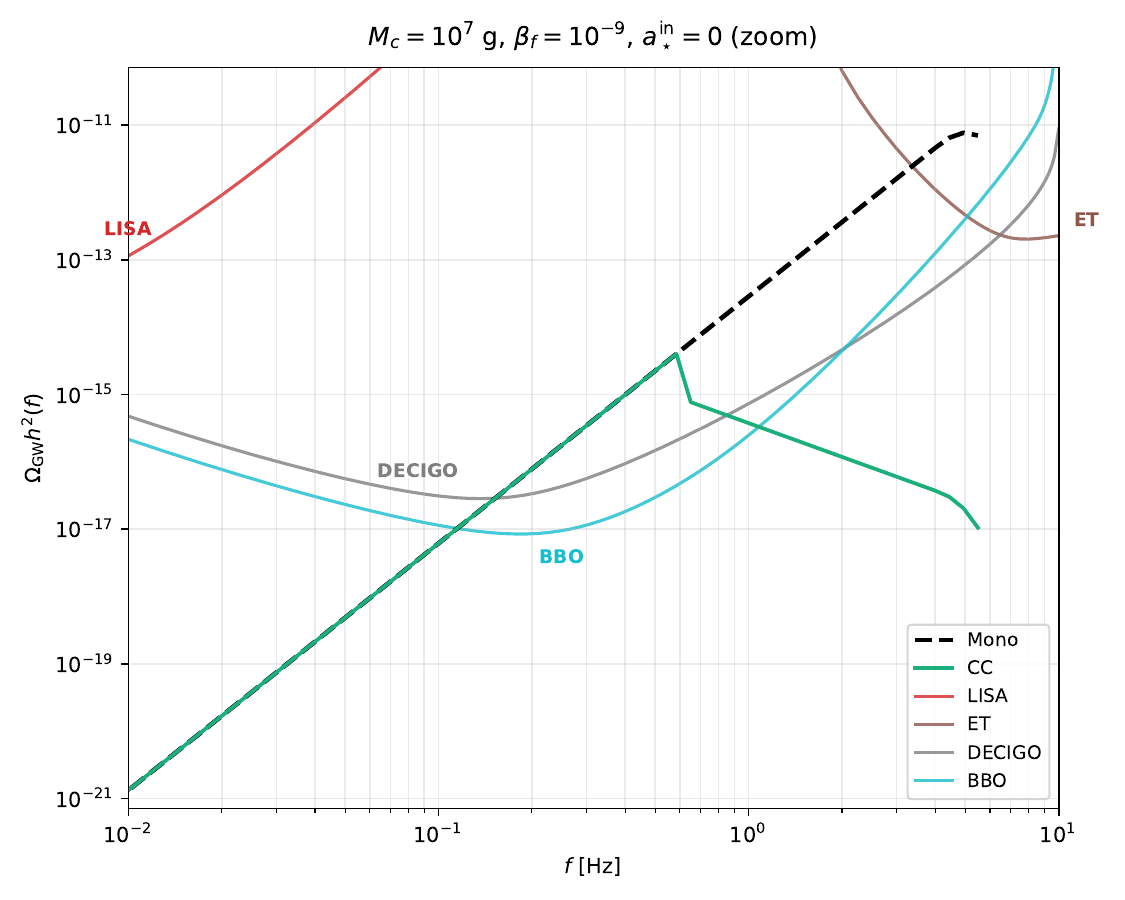}
\caption{Zoom of Fig.~\ref{fig:sigw_landscape} ($a_\star^{\rm in}=0$) onto
$f\in[10^{-2},10^{1}]$~Hz, isolating the Mono and CC spectra -- the only
two of the five mass-distribution channels that approach the projected
sensitivity curves of LISA, the Einstein Telescope, DECIGO and BBO over
the frequency range shown in Fig.~\ref{fig:sigw_landscape}; LN, PL, MP
and MM are omitted here, as Fig.~\ref{fig:sigw_landscape} already shows
they remain far below all four curves throughout. Colour coding and
detector curves are as in Fig.~\ref{fig:sigw_landscape}; the
detector-accessible band is not shaded here, since the whole frequency
range shown already lies inside it. A direct, point-by-point
comparison against the loaded sensitivity curves shows that Mono
exceeds DECIGO over $f\in[0.163,5.49]$~Hz and BBO over
$f\in[0.118,5.49]$~Hz, and exceeds the Einstein Telescope curve over
the narrower range $f\in[3.58,5.49]$~Hz bracketing its own peak at
$f_{\rm peak}\simeq4.9$~Hz (Table~\ref{tab:sigw_freq_today}); CC,
suppressed well below Mono (Table~\ref{tab:sigw_spin0}), still exceeds
DECIGO over $f\in[0.163,0.806]$~Hz and BBO over
$f\in[0.118,0.997]$~Hz around its own peak at $f_{\rm peak}\simeq0.6$~Hz,
but never exceeds the Einstein Telescope curve. Neither spectrum ever
exceeds the LISA curve within this window.}
\label{fig:sigw_landscape_zoom}
\end{figure}
These crossings (Fig.~\ref{fig:sigw_landscape_zoom}) place the
monochromatic peak, $f_{\rm peak}^{\rm mono}\simeq4.9$~Hz for all
three spins (Table~\ref{tab:sigw_freq_today}; Figs.~\ref{fig:sigw_landscape_gaussian} and~\ref{fig:sigw_landscape_fishbach}), squarely within reach
of DECIGO and BBO, and close to, but still inside, the Einstein
Telescope's projected sensitivity; the critical-collapse peak reaches
DECIGO and BBO as well, over a narrower band around its own
$f_{\rm peak}^{\rm CC}\simeq0.6$~Hz, but falls short of the Einstein
Telescope throughout. The multimodal population, by contrast, peaks
five orders of magnitude lower, at
$f_{\rm peak}^{\rm mix}\sim(1.9$--$3.6)\times10^{-5}$~Hz depending on
spin, far below the reach of any of the four detectors considered
here.
\subsection{Contribution to the Radiation Energy Density}
\label{sec:sigw_neff}

Once produced, the induced gravitational waves studied here behave as
free-streaming dark radiation: being tensor perturbations propagating
on the background metric, they decouple from the thermal bath
immediately upon production and subsequently redshift as radiation.
Any such species produced before neutrino decoupling contributes to
the effective number of relativistic species through the standard
relation
\begin{equation}
\int\Omega_{\rm GW}h^2(f)\,d\ln f=\frac{7}{8}\left(\frac{4}{11}
\right)^{4/3}\Omega_\gamma h^2\,\Delta N_{\rm eff}^{\rm GW}\simeq
5.6\times10^{-6}\,\Delta N_{\rm eff}^{\rm GW},
\label{eq:sigw_Neff}
\end{equation}
where $\Omega_\gamma h^2\simeq2.47\times10^{-5}$ is the present photon
energy density~\cite{aghanim2020planck}, and the left-hand side is the
integrated energy density $\Omega_{\rm GW}^{\rm tot}h^2$ already
defined in Sec.~\ref{sec:sigw_observables}. We use
Eq.~\eqref{eq:sigw_Neff} below to translate the total energy density
of each induced spectrum into the corresponding
$\Delta N_{\rm eff}^{\rm GW}$, and to compare it with current and
forecast bounds.

\begin{figure}[!htbp]
\centering
 \includegraphics[width=0.85\textwidth]{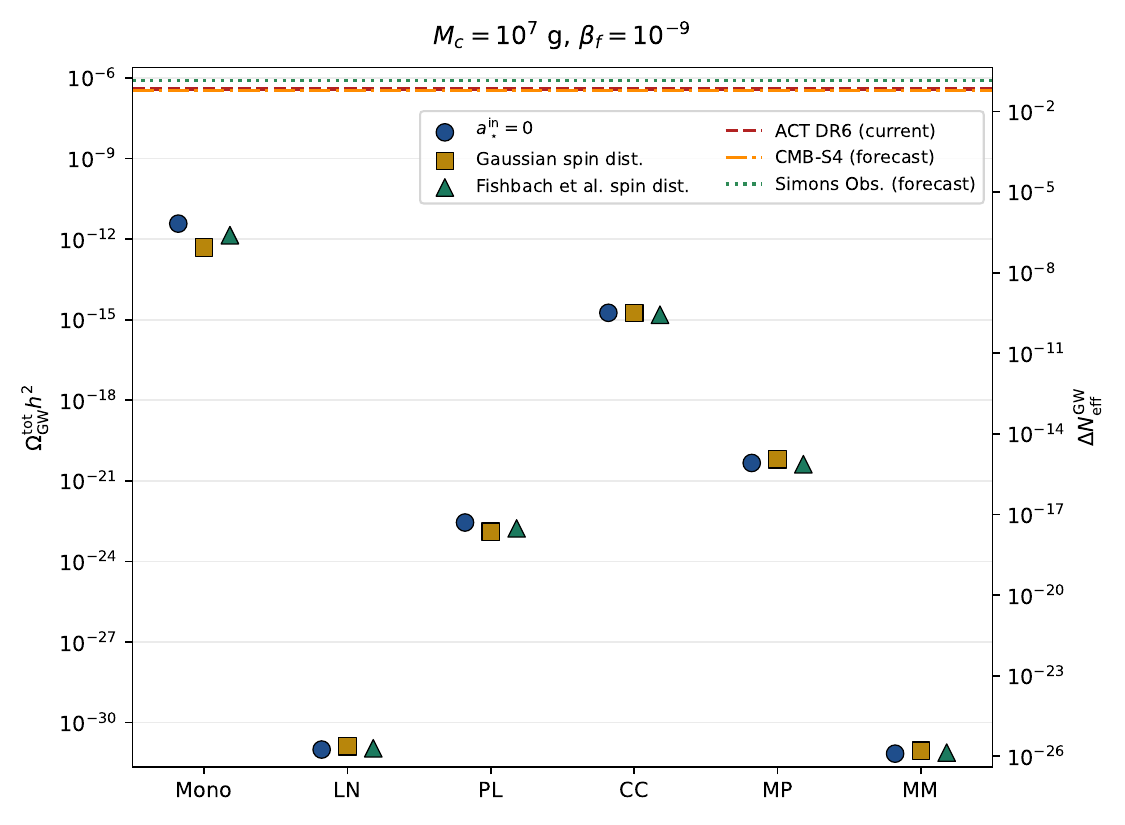}
\caption{Total energy density of the induced background,
$\Omega^{\rm tot}_{\rm GW}h^2$, for the monochromatic population and
the five mass distributions, in the three spin configurations,
compared with the current (ACT~DR6~\cite{calabrese2025atacama})
and forecast (CMB-S4~\cite{abazajian2016cmb}, Simons
Observatory~\cite{ade2019simons}) $\Delta N_{\rm eff}$ bounds.}
\label{fig:sigw_total_vs_bounds}
\end{figure}

\begin{table}[!htbp]
\centering
\begin{threeparttable}
\caption{Predicted total energy density of the induced background and
the corresponding $\Delta N_{\rm eff}$, compared with current and
forecast bounds\tnote{a}. Ranges are over the six populations (monochromatic
and five mass distributions) of each spin configuration.}
\label{tab:sigw_cmb_comparison}
\small
\begin{tabular}{lccc}
\toprule
Observable & This work & Current bound & Forecast bound \\
\midrule
$\Omega^{\rm tot}_{\rm GW}h^2$, $a_\star^{\rm in}=0$ & [7.00e-32, 3.77e-12] & 3.92e-07 & 3.36e-07 (CMB-S4) / 7.84e-07 (SO) \\
$\Omega^{\rm tot}_{\rm GW}h^2$, Gaussian & [9.01e-32, 4.90e-13] & 3.92e-07 & 3.36e-07 (CMB-S4) / 7.84e-07 (SO) \\
$\Omega^{\rm tot}_{\rm GW}h^2$, Fishbach et al. & [7.63e-32, 1.40e-12] & 3.92e-07 & 3.36e-07 (CMB-S4) / 7.84e-07 (SO) \\
\midrule
$\Delta N_{\rm eff}$, $a_\star^{\rm in}=0$ & [1.25e-26, 6.72e-07] & 0.07 & 0.06 (CMB-S4) / 0.14 (SO) \\
$\Delta N_{\rm eff}$, Gaussian & [1.61e-26, 8.76e-08] & 0.07 & 0.06 (CMB-S4) / 0.14 (SO) \\
$\Delta N_{\rm eff}$, Fishbach et al. & [1.36e-26, 2.50e-07] & 0.07 & 0.06 (CMB-S4) / 0.14 (SO) \\
\bottomrule
\end{tabular}
\begin{tablenotes}
\small
\item[a] All bounds are quoted at 95\% CL ($2\sigma$). The CMB-S4
forecast, $\Delta N_{\rm eff}<0.06$, is native at this
level~\cite{abazajian2016cmb}. The Simons Observatory forecast is
native as $\sigma(N_{\rm eff})=0.07$ (baseline, $1\sigma$)
~\cite{ade2019simons}; we double it to $0.14$ for a uniform 95\% CL
comparison. The ACT~DR6 bound is derived from $N_{\rm
eff}=2.89\pm0.11$ (68\% CL, combined with primordial helium and
deuterium abundances)~\cite{calabrese2025atacama}: with $N_{\rm
eff}^{\rm SM}=3.045$, this gives $\Delta N_{\rm eff}=-0.155\pm0.11$
(68\% CL), whose one-sided 95\% CL upper limit,
$-0.155+2(0.11)\simeq0.07$, is the value quoted here.
\end{tablenotes}
\end{threeparttable}
\end{table}

\subsection{Discussion}
\label{sec:sigw_discussion}

Our fiducial choice $\beta_f=10^{-9}$ departs deliberately from the value $\beta_f=10^{-3}$ used in the Hawking-channel analysis of Refs.~\cite{toghrai2026neff,toghrai2026dm}: that larger value is excluded by many orders of magnitude once the poltergeist resonance is included ($\Omega_{\rm GW}^{\rm tot}h^2\sim10^{20}$ at $\beta_f=10^{-3}$). We instead retain throughout this section the smaller $\beta_f=10^{-9}$ -- still comfortably super-critical, $\beta_f/\beta_c\simeq1.8\times10^{3}$, so that PBH domination proceeds as required -- which brings the $\Delta N_{\rm eff}^{\rm GW}$ values of Table~\ref{tab:sigw_cmb_comparison} (Fig.~\ref{fig:sigw_total_vs_bounds}) to
between five (monochromatic) and twenty-five (log-normal, multimodal)
orders of magnitude below
both the current ACT~DR6 bound~\cite{calabrese2025atacama} and the
forecast sensitivity of CMB-S4~\cite{abazajian2016cmb} and the Simons
Observatory~\cite{ade2019simons}.

This large, channel-dependent margin has a specific physical origin.
The ratio $R_{\rm tot}\equiv\Omega_{\rm GW}^{\rm tot,\,mix}h^2/
\Omega_{\rm GW}^{\rm tot,\,mono}h^2\simeq1.9\times10^{-20}$ between the
multimodal mixture and the monochromatic reference
(Table~\ref{tab:sigw_spin0}) is fixed entirely by the width-dependent
suppression of Secs.~\ref{sec:width_dependence}--\ref{sec:mix_eqs} and
is, to excellent approximation, independent of $\beta_f$: rescaling
$\beta_f$ moves every population's amplitude by the same overall
prefactor, so the ratios of Eq.~\eqref{eq:sigw_ratios} are left
unchanged. Consequently, $\Delta N_{\rm eff}$ constrains $\beta_f$
meaningfully only through the narrowest channels (monochromatic and
critical collapse), whose predicted $\Delta N_{\rm eff}^{\rm GW}$ can
be raised to order the bound itself by increasing $\beta_f$ toward
$\sim\!10^{-8}$; the realistic, broad multimodal population predicted
by the inflationary embedding of Ref.~\cite{toghrai2026dm} instead
remains some twenty orders of magnitude below the floor of any
conceivable $\Delta N_{\rm eff}$ measurement, for any $\beta_f$
consistent with PBH domination ($\beta_f>\beta_c$).

Beyond this frequency-integrated constraint, the frequency-resolved
spectra of Fig.~\ref{fig:sigw_landscape} offer a complementary, direct
test -- but again only for the narrow channels. At $\beta_f=10^{-9}$,
a point-by-point comparison against the loaded sensitivity curves
(Fig.~\ref{fig:sigw_landscape_zoom}) shows the monochromatic peak
($f_{\rm peak}\simeq4.9$~Hz, $\Omega_{\rm peak}h^2\simeq7.7\times10^{-12}$)
exceeding the Einstein Telescope~\cite{punturo2010einstein} curve over
$f\simeq3.6$--$5.5$~Hz and the DECIGO~\cite{kawamura2011decigo} and
BBO~\cite{crowder2005bbo} curves over the substantially wider range
$f\simeq0.12$--$5.5$~Hz; the critical-collapse channel
($f_{\rm peak}\simeq0.6$~Hz, $\Omega_{\rm peak}h^2\simeq4.0\times10^{-15}$)
still exceeds DECIGO and BBO over $f\simeq0.12$--$1.0$~Hz around its
own peak, but never reaches the Einstein Telescope curve; the
remaining channels (log-normal, power-law, metric-preheating, and
their multimodal combination) are suppressed by a further
$R_\Omega\le1.3\times10^{-9}$ relative to the monochromatic peak
(Table~\ref{tab:sigw_spin0}) and lie far below the sensitivity of any
planned detector.

This comparison carries one methodological caveat. The LISA, DECIGO
and BBO curves used throughout are the power-law-integrated
sensitivity curves of Ref.~\cite{schmitz2021new}, which already fold
in an assumed observation time and signal-to-noise threshold, whereas
the Einstein Telescope curve is the single-detector ET-D strain noise
amplitude spectral density of Ref.~\cite{hild2011sensitivity},
converted to $\Omega_{\rm GW}h^2$ without an equivalent
cross-correlated, power-law-integrated treatment. The four curves are
therefore not compared on fully equal methodological footing: part of
the narrower crossing range found above for the Einstein Telescope,
relative to the substantially wider range found for DECIGO and BBO,
reflects this difference in treatment rather than detector reach
alone, and the comparison should be read with this caveat in mind.

For log-normal and the multimodal mixture in particular, this suppression is so severe that the poltergeist resonance itself is pushed down to $f\sim2$--$4\times10^{-5}$~Hz, below the detector band (Fig.~\ref{fig:sigw_spectra_spin0}): across the entire observable range the spectrum is a pure suppression tail, $\Omega_{\rm GW}h^2\propto f^{-5/3}$, with no resonant peak left to observe, rather than a shifted or broadened version of the monochromatic feature.

Taken together, these results reshape what a (non-)detection of this
signal would mean. Because a $\beta_f$ rescaling moves narrow and
broad populations together without closing the roughly twenty orders
of magnitude separating them, a future detection in the LISA/ET/DECIGO
band or in $\Delta N_{\rm eff}$ would favor a PBH population far
narrower than the multimodal mixture predicted by the inflationary
embedding of Ref.~\cite{toghrai2026dm} -- effectively a near-monochromatic
or critical-collapse-dominated formation history -- over the broad,
realistic mixture itself. Conversely, a null result at these
sensitivities is equally consistent with, and indeed generically
expected under, the broad multimodal scenario, and should not be read
as disfavoring it.

As Figs.~\ref{fig:sigw_landscape}--\ref{fig:sigw_landscape_zoom}
show, the multimodal scenario and the other extended mass
distributions (log-normal, power-law and metric preheating) are not
detectable by LISA, the Einstein Telescope, DECIGO or BBO: their
spectra peak at $f\sim10^{-5}$--$10^{-2}$~Hz, with amplitudes far
below the projected sensitivities, down to
$\Omega_{\rm GW}h^2\sim10^{-31}$ for the multimodal mixture. These
detectors were not designed for such signals, and these scenarios may
only become accessible to future observational missions operating at
lower frequencies, down to the microhertz band, and with a
sensitivity well beyond current designs.

\section{Conclusion and Perspectives}\label{sec:conclusions}

Building on the multimodal, spin-extended framework developed and
validated in Refs.~\cite{toghrai2026neff, toghrai2026dm}, we have
studied the scalar-induced gravitational-wave (SIGW) background
produced when a realistic population of primordial black holes --
combining four formation channels (log-normal, power-law,
critical-collapse and metric-preheating) together with an extended
spin distribution -- comes to dominate the energy density of the
early universe and subsequently reheats it through evaporation,
resonantly amplifying the induced spectrum through the poltergeist
mechanism. Starting from the general suppression-factor expression of
Eq.~\eqref{eq:SPhi_general}, which reproduces the known monochromatic
and universal-tail limits of Eqs.~\eqref{eq:SPhi_mono}
and~\eqref{eq:SPhi_ext}, we extended existing single-channel,
non-rotating calculations~\cite{gouttenoire2026sigw,
gouttenoire2026reduced, he2026universal} in three directions.

First, the individual-channel analysis of
Sec.~\ref{sec:width_dependence} confirmed the expected width-dependent
transition: the ratio $k_{w,i}/k_{{\rm uv},i}$ orders the four
channels from critical collapse, closest to the monochromatic
prediction, to log-normal, most strongly suppressed, with metric
preheating and the power law in between: $\mathcal{T}=1.38\times10^{-2}$ (CC), $1.23\times10^{-3}$ (MP),
$9.64\times10^{-4}$ (PL) and $3.91\times10^{-6}$ (LN), with
$R_\Omega$ (and correspondingly $R_{\rm tot}$) ranging from
$5.18\times10^{-4}$ (CC) down to $2.60\times10^{-20}$ (LN) relative
to the monochromatic peak (Table~\ref{tab:sigw_spin0}). Second, combining the four
channels into a physically motivated multimodal mixture -- with
weights fixed by an independent inflationary
embedding~\cite{toghrai2026dm} rather than left as a free parameter --
showed that the high-frequency tail of the mixed spectrum is set by
whichever channel has the broadest mass support (the log-normal
channel, for any $\alpha_{\rm LN}>0$), while the amplitude and
location of the transition at intermediate frequencies, the band most
relevant for LISA and the Einstein Telescope, depend sensitively on
the weighting scheme adopted.
This multimodal mixture is the central result of this work. Third, a
sensitivity study of two benchmark spin distributions -- a
merger-driven profile and a near-extremal benchmark, neither advanced
as a prediction for how this population came to rotate -- showed that
spin shifts the transition scale $k_{\rm spin}$ without moving these
strictly monochromatic populations off the $k^{-1/3}$ asymptotic slope
of Eq.~\eqref{eq:SPhi_mono}: the peak frequency is left unchanged
($R_f=1$ for both $a_\star^{\rm in}=0.8$ and $0.99$), because at this
benchmark the suppression factor $S_\Phi(k)$ stays at unity across the
entire domain of validity of the resonant-peak formula, $k_{\rm
eq}<k\le k_{\rm uv}$; the spin-induced shift of $S_\Phi$ only sets in
beyond $k_{\rm uv}$, outside that window (Fig.~\ref{fig:sigw_SPhi_mono}).
The peak amplitude, by contrast, is not spin-invariant: the
closed-form eMD$\to$RD baseline itself is evaluated along each spin's
own evaporation trajectory, so the shorter eMD phase of a spinning
population (larger $k_{\rm eva}/k_{\rm uv}$), together with the smaller
shifts in $k_{\rm uv}$ and $g_\star(T_{\rm fin})$, suppresses the peak by
a factor of
$\sim\!2.7$ at $a_\star^{\rm in}=0.8$ and $\sim\!7.7$ at
$a_\star^{\rm in}=0.99$ ($R_\Omega=R_{\rm tot}\simeq0.37$ and $0.13$,
respectively). $\mathcal{T}$ itself is not meaningful for these rows
(see note to Table~\ref{tab:sigw_mono}).

The resulting backgrounds remain consistent with current and forecast
bounds on the effective number of relativistic species: for all six
populations and three spin configurations considered,
$\Delta N_{\rm eff}^{\rm GW}$ stays between five and twenty-five
orders of magnitude below the ACT~DR6 bound~\cite{calabrese2025atacama}
and is not accessible to CMB-S4~\cite{abazajian2016cmb} or
the Simons Observatory~\cite{ade2019simons} (Sec.~\ref{sec:sigw_neff},
Table~\ref{tab:sigw_cmb_comparison}).
At the same time, only the narrow, near-monochromatic limit of the
mass distribution -- the monochromatic population itself and, to a
lesser extent, the critical-collapse channel -- peaks within the
decihertz band targeted by DECIGO~\cite{kawamura2011decigo} and
BBO~\cite{crowder2005bbo} and, for the monochromatic peak, the
sensitivity window of the Einstein Telescope~\cite{punturo2010einstein},
while lying outside the LISA band~\cite{amaroseoane2017lisa}; the realistic multimodal mixture introduced above peaks five orders of magnitude lower in frequency and is suppressed in amplitude by
$R_\Omega\simeq1.8\times10^{-20}$ relative to the monochromatic peak,
placing it far below the reach of any detector considered here
(Sec.~\ref{sec:sigw_discussion}). The mass- and spin-dependence
established here is therefore a genuinely testable prediction for the
coming decade in the narrow-channel limit, while a null result at
these sensitivities is equally consistent with, and indeed
generically expected under, the broad multimodal scenario favoured by
the inflationary embedding of Ref.~\cite{toghrai2026dm}, and should not
be read as disfavoring it.

Two caveats temper this picture. The spin configurations used
throughout are benchmarks rather than a self-consistent formation-time
prediction: the extrapolation of the Fishbach et al.\ profile from
stellar to primordial black holes, and the approximation of a single
spin distribution applied uniformly across channels whose mean masses
span nearly five decades, are discussed at length in
Ref.~\cite{toghrai2026dm}, and the suggestive link drawn in
Sec.~\ref{sec:spin_dist} between the metric-preheating channel and a
near-extremal endpoint spin remains just that -- a plausible formation
environment rather than a derivation, since whether this channel's
matter-dominated phase ends early enough to avoid washing out any
acquired spin~\cite{dejong2023mdspin} remains an open question. The operational definition of $t_{\rm evap}^{\rm tot}$ needed for the
log-normal channel's formally unbounded support was handled by regulating
$\tau_{L,\max}$ directly at the level of the mass grid, rather than
through the $\epsilon$-truncation of Sec.~\ref{sec:SPhi_general},
eliminating any dependence on that choice of cutoff
(Sec.~\ref{sec:sigw_setup}).

Looking ahead, four directions follow naturally from this work. The
inflationary embedding of Ref.~\cite{toghrai2026dm}, which here fixes
the channel weights as an input, could instead be extended to predict
them directly, removing the last external input to the multimodal
mixture. The suggestive link between the metric-preheating channel and
a near-extremal endpoint spin (Sec.~\ref{sec:spin_dist}) calls for a
dedicated numerical-relativity study of spin retention through that
channel's matter-dominated phase, to settle the washout question left
open above. Third, as LISA, the Einstein Telescope, and
CMB-S4/Simons Observatory data accumulate over the coming decade, a
joint analysis combining the frequency-domain and $\Delta N_{\rm eff}$
constraints derived here could bound $\beta_f$ simultaneously with the
mass- and spin-distribution parameters, rather than treating these
constraints separately as done here. Finally, since the broad and
multimodal populations studied here remain out of reach of all
planned detectors, probing them will require future observational
missions operating at lower frequencies, down to the microhertz band,
with a sensitivity many orders of magnitude beyond current designs.

\section*{Declarations}

\subsection*{Ethics approval and consent to participate}
Not applicable.

\subsection*{Consent for publication}
Not applicable.

\subsection*{Availability of data and materials}
This manuscript has no associated data. All numerical results are
presented within the article and can be reproduced with the code
described below.

\subsection*{Code Availability}
The calculations throughout this work were performed with SIGW-multimodal code, openly available on Zenodo at \url{https://doi.org/10.5281/zenodo.25461670}.
This release also includes the necessary modules from FRISBHEE code developed in ~\cite{cheek2023evaporation, toghrai2026neff, toghrai2026dm}.
The projected sensitivity curves used in Fig.~\ref{fig:sigw_landscape} and throughout
Sec.~\ref{sec:sigw_signatures} are the power-law-integrated sensitivities of LISA, DECIGO
and BBO from Ref.~\cite{schmitz2021new}, openly available on Zenodo at
\url{https://doi.org/10.5281/zenodo.3689582}, and the ET-D sensitivity of the Einstein
Telescope from Ref.~\cite{hild2011sensitivity}.

\subsection*{Competing interests}
The authors declare that they have no conflict of interest.

\subsection*{Funding}
This research did not receive any specific grant from funding
agencies in the public, commercial, or not-for-profit sectors.

\subsection*{Authors' contributions}
\textbf{Y.~Ouchhaine:} Conceptualization, Methodology, Software,
Formal analysis, Investigation, Writing -- original draft,
Visualization.
\textbf{T.~Toghrai:} Methodology, Software, Validation, Writing --
review \& editing.
\textbf{A.~Daassou:} Conceptualization, Methodology, Software,
Validation, Writing -- review \& editing, Supervision, Project
administration.
\textbf{R.~Benbrik:} Supervision, Writing -- review \& editing,
Funding acquisition.

\subsection*{Acknowledgements}
The authors acknowledge the support of the Laboratory of Physics,
Energy, Environment, and Applications (LP2EA), Faculty of Applied
Sciences of Safi, Cadi Ayyad University, for providing the research
facilities used in this work.

\bibliographystyle{unsrtnat}
\bibliography{references1}

\end{document}